\documentclass[12pt,a4paper]{article}
\usepackage[T1]{fontenc}
\usepackage[utf8]{inputenc}
\usepackage{amsmath,amssymb}
\usepackage{mathptmx}
\usepackage[scaled=.90]{helvet}
\usepackage[nopatch=footnote]{microtype}
\usepackage{booktabs,graphicx,geometry,xcolor,caption,titlesec,fancyhdr,tabularx,array}
\usepackage[unicode,colorlinks=true,allcolors=tealref]{hyperref}
\definecolor{ink}{HTML}{111111}
\definecolor{tealref}{HTML}{17496B}
\definecolor{soft}{HTML}{51697B}
\definecolor{line}{HTML}{B7CFD5}
\newcommand{\running}{Finite van der Waals fireball}
\newcommand{\byline}{Ya. D. Krivenko-Emetov}
\newcommand{\footmark}{Statistical physics of hadronic matter}
\renewcommand{\headrule}{\hbox to\headwidth{\color{line}\leaders\hrule height .6pt\hfill}}
\titleformat{\section}{\color{ink}\bfseries\fontsize{14}{17}\selectfont\raggedright}{\thesection.}{.4em}{}
\titleformat{\subsection}{\color{ink}\bfseries\fontsize{12}{14}\selectfont\raggedright}{\thesubsection.}{.42em}{}
\titlespacing*{\section}{0pt}{9pt plus 1pt}{4pt}
\titlespacing*{\subsection}{0pt}{7pt plus 1pt}{3pt}
\newcommand{\fig}[2]{\par\begin{figure}[!htb]\centering
\includegraphics[width=.965\linewidth,height=.50\textheight,keepaspectratio]{#1_en.pdf}\caption{#2}\label{fig:#1}\end{figure}\par}
\newcommand{\tab}[3]{\par\begin{table}[!htb]\caption{#2}\label{tab:#1}\centering\small #3\end{table}\par}
\newcommand{\fm}{\mathrm{fm}}\newcommand{\MeV}{\mathrm{MeV}}
\newcommand{\unitp}{\MeV\,\fm^{-3}}
\newcommand{\dd}{\mathrm d}
\newcommand{\e}{\mathrm e}
\newcommand{\vv}{\operatorname{Var}}

\newcommand{\doi}[1]{\href{https://doi.org/#1}{\textsf{doi\hspace{.35em}#1}}}
\newcommand{\pre}[1]{\href{https://arxiv.org/abs/#1}{\textsf{arXiv\hspace{.3em}#1}}}
\newcommand{\lead}[1]{\par\noindent{\color{tealref}\bfseries #1}\enspace}
\usepackage{setspace}\usepackage[section]{placeins}
\begin{document}
\frenchspacing
\setlength{\abovedisplayskip}{9pt}\setlength{\belowdisplayskip}{9pt}\setlength{\jot}{4pt}
\begin{center}{\LARGE\bfseries Finite-size and finite-reservoir effects in the van der Waals model of a fireball: from hot hadron gas to baryon-rich nuclear matter\par}\vspace{7pt}{\large\byline\({}^{1,2}\)\par}\vspace{3pt}{\small \({}^{1}\)\,National Technical University of Ukraine “Igor Sikorsky Kyiv Polytechnic Institute”, Kyiv, Ukraine\par\({}^{2}\)\,Institute for Nuclear Research, National Academy of Sciences of Ukraine, Kyiv, Ukraine\par}\end{center}
\begin{abstract}\noindent This paper examines particle exchange between a selected region of a hadronic fireball and the surrounding matter. For a finite reservoir the statistical weight involves the integral of its chemical potential over the number of particles exchanged. Direct summation for systems of up to 13\,000 particles tests the finite-size corrections derived here for the saddle point approximation. Pairs on opposite sides of the internal boundary contribute to charge fluctuations even when the bulk second virial coefficient vanishes. The analysis includes Bose and Fermi statistics and relates the particle-number variance to the isothermal susceptibility. A nuclear functional fixed by the saturation density, binding energy and incompressibility $K_0=240$ MeV predicts a liquid--gas critical temperature of 17.24 MeV and pressure of 0.269 MeV fm$^{-3}$. At 10 MeV and saturation density, in one quarter of the volume of a system with 13\,000 baryons, the baryon-number variance is 3.16 times that of the Fermi van der Waals model. With the same saturation constraints, reducing the constant kinetic effective mass raises the critical temperature, whereas the density dependence examined here lowers it. Cold equations of state illustrate the low-temperature limit of the response of a degenerate Fermi liquid. The discussion distinguishes the effects of composition and pairing.\end{abstract}

\section{Introduction}

In a collision of heavy nuclei, strongly heated nuclear matter is produced. At high collision energies it passes through a quark-gluon plasma stage, expands and cools. After hadronization, it consists mainly of hadrons of different species. Initially, particles can still be produced or absorbed in inelastic reactions. These reactions eventually become rare (chemical freeze-out), and elastic collisions cease at a later stage (kinetic freeze-out). The model considered below is intended for hadronic matter before local equilibrium is lost. It does not describe the transition from quark matter to hadronic matter itself.

At lower beam energies the situation is different. The fireball is then formed mainly from stopped baryons, and no preceding quark-gluon plasma stage is required. The same finite-system thermodynamics links the hot hadron gas with the response of compressed nuclear matter, and the cold equilibrium limit provides an additional reference. These regimes are discussed in Sec.~\ref{sec:baryon}; they are not successive stages of one collision.

The van der Waals model is convenient for describing interactions between hadrons at short distances. The joint work with Gorenstein and Kostyuk~\cite{gkk} extended the excluded-volume method to a gas of several particle species. Ref.~\cite{old} subsequently considered attraction and the finite nuclear fireball, deriving thermodynamic quantities by the saddle point method. Attraction in the grand canonical hadron gas was considered earlier in~\cite{attr}, and the chemical potentials of the mesonic and nucleonic components in a joint paper with Smetana~\cite{smet}. A multicomponent van der Waals equation with separate attraction and repulsion terms was also studied in Ref.~\cite{multi}. The original formulation of Ref.~\cite{old} serves as the starting point for two questions. How does the statistical weight of a subsystem change when its surroundings are finite? How do the outer boundary and the internal dividing surface affect the pair interaction?

Why can statistical physics be applied to such a short-lived system? The pion decoupling time inferred by ALICE from femtoscopic measurements in central Pb--Pb collisions is about \mbox{10--13}~\(\fm/c\)~\cite{alice}, i.e. several \(10^{-23}\) s. What matters, however, is not the lifetime itself: the relaxation time in a selected volume must be shorter than the time over which its temperature and density change. For example, the kinetic calculation of Ref.~\cite{song} gives a pion chemical relaxation time of about \(7\,\fm/c\) at 160 MeV. Chemical equilibrium therefore cannot be assumed throughout the entire hadronic stage.

\fig{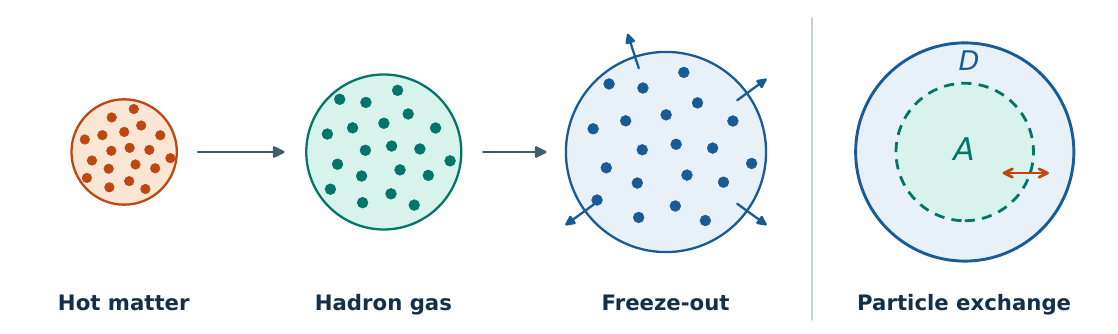}{Expansion and cooling in a high-energy collision (left). The separate sketch on the right shows particle exchange during the hadronic stage. The dashed circle separates the selected volume $A$ from the reservoir $D$. The drawing is schematic.}

Figure~\ref{fig:stages} identifies a region \(A\) and the remainder \(D\). Initially, each region is assumed to be in local equilibrium, with the same temperature at a given instant. Particle exchange between the regions can then be treated statistically. The first approximation neglects interactions across the internal dividing surface. Their contribution is calculated separately below. Related treatments of finite subsystems with conserved charges are given in Refs.~\cite{pob,sam,samq,sam3,barej}.

The number of particles observed in central heavy-ion collisions can reach many thousands. For example, for Pb--Pb at \(\sqrt{s_{NN}}=5.02\) TeV, ALICE estimates a total charged-particle multiplicity of \(21400\pm1300\) in the 0--5\% most central events~\cite{alicen}. The systems considered here contain up to 13\,000 particles. The total final multiplicity should not be identified with the number of particles in one local volume: if the particle number is increased at fixed density, the volume grows accordingly. This distinction is important when the saddle point approximation is tested.

\section{One-component van der Waals gas}\label{sec:one}

\subsection{Partition function and equation of state}

Consider a one-component gas of \(N\) particles of mass \(m\), occupying a volume \(V\) at temperature \(T\). The density is \(n=N/V\). Temperature and energies are expressed in MeV, with \(k_B=c=1\). For lengths in femtometres the conversion factor \(\hbar c=197.3269804\,\MeV\,\fm\) is retained explicitly. Momentum \(p\) is expressed in MeV. The classical approximation adopted first retains the relativistic energy \(E(p)=\sqrt{p^2+m^2}\), including the rest energy. Denote the one-particle integral per internal state by \(\varphi(m,T)\):

\begin{equation}\label{phi}
\begin{aligned}\varphi(m,T)&=\frac{1}{2\pi^2(\hbar c)^3}\int_0^\infty p^2\e^{-\sqrt{p^2+m^2}/T}\dd p\\&=\frac{m^2T}{2\pi^2(\hbar c)^3}K_2(m/T).\end{aligned}
\end{equation}

Here \(K_2\) is a modified Bessel function. If the particle has \(g\) internal states, the one-particle partition function is \(Vg\varphi(m,T)\). For independent identical classical particles, the canonical partition function is

\begin{equation}\label{ideal}
Z^{(0)}(V,T,N)=\frac{[Vg\varphi(m,T)]^N}{N!}.
\end{equation}

Let the interaction between particles separated by a distance \(r\) be given by a potential \(U(r)\). The Boltzmann weight of a pair is \(\exp[-U(r)/T]\). In a dilute gas, pair correlations give the leading correction to the ideal-gas pressure. Following Ref.~\cite{old}, introduce the second virial coefficient

\begin{equation}\label{B}
B(T)=\frac12\int\left[1-\e^{-U(r)/T}\right]\dd^3r.
\end{equation}

For repulsion, \(U(r)>0\), the expression in brackets is positive; for attraction, it is negative. As an illustration, use an impenetrable core of diameter \(d=2R_0\), where \(R_0\) is the core radius of one particle, followed by a square well of depth \(u>0\) extending to a distance \(L\) (Fig.~\ref{fig:well}):

\begin{equation}\label{U}
U(r)=\begin{cases}+\infty,&r<d,\\-u,&d\leq r<L,\\0,&r\geq L.\end{cases}
\end{equation}

The cores of two identical particles cannot overlap, so the distance between their centres in every allowed configuration satisfies \(r\geq2R_0=d\).

\fig{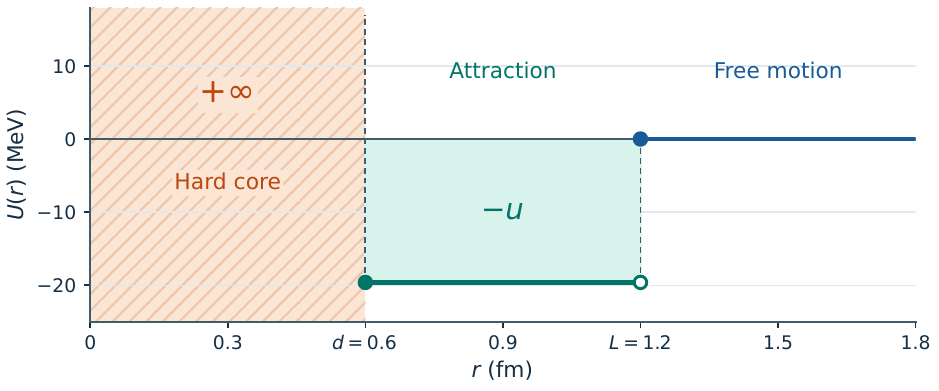}{Hard core of diameter $d=2R_0=0.60$ fm and attractive well extending to $L=1.20$ fm. With $u=147\ln(8/7)\,\MeV\simeq19.629\,\MeV$ the bulk coefficient $B(T)$ vanishes at $T=147$ MeV. The open and filled circles specify the value at the jump at $L$.}

In the first region the integrand in Eq.~\eqref{B} equals one; in the second it equals \(1-\exp(u/T)\); and in the third it vanishes. Integration thus gives

\begin{equation}\label{well}
\begin{aligned}B(T)&=2\pi\int_0^d r^2\dd r-2\pi(\e^{u/T}-1)\int_d^L r^2\dd r\\&=b-(c_0-b)(\e^{u/T}-1),\\b&=\frac{2\pi d^3}{3},\qquad c_0=\frac{2\pi L^3}{3}.\end{aligned}
\end{equation}

If \(u/T\ll1\), then \(\exp(u/T)-1\simeq u/T\), so that \(B(T)\simeq b-a/T\), where \(a=u(c_0-b)\). At \(u=90\) MeV and \(T=147\) MeV, this linearization underestimates the magnitude of the attractive term by about 27.5\%. The linearization must therefore be checked even when \(|B(T)|\) is small. The virial expansion also requires low density and control of higher orders; a cancellation of two large contributions to \(B(T)\) does not by itself guarantee either.

In Ref.~\cite{old}, interactions were introduced by replacing \(V\) with \(V-B(T)N\) in the ideal-gas partition function. The same prescription gives

\begin{equation}\label{Zev}
Z(V,T,N)=\frac{[g\varphi(m,T)]^N}{N!}[V-B(T)N]^N,\quad V-B(T)N>0.
\end{equation}

Write the logarithm of the partition function and use the canonical definition of pressure:

\begin{align*}\ln Z&=N\ln[g\varphi(m,T)]-\ln N!+N\ln[V-B(T)N],\\P&=T\left(\frac{\partial\ln Z}{\partial V}\right)_{T,N}=\frac{TN}{V-B(T)N}.\end{align*}

\begin{equation}\label{Pev}
P=\frac{Tn}{1-B(T)n}\simeq Tn+TB(T)n^2\quad (|B(T)n|\ll1).
\end{equation}

The first term is the ideal-gas pressure and the second is the leading interaction correction. Here \(B(T)\) does not depend on \(V\); the change of the pair integral near the outer surface is treated in Sec.~\ref{sec:edge}. At high density the rational expression is a model continuation of the second virial approximation rather than an exact result.

To determine finite-volume corrections, it matters how many distinct pairs can be formed by \(N\) particles. Each particle has \(N-1\) partners, but each pair is then counted twice. There are therefore \(N(N-1)/2\) distinct pairs. In a large uniform volume the mean contribution of one pair to the deviation of the statistical weight from unity is \(-2B(T)/V\). Keeping the first pair contribution to the logarithm of the partition function gives

\begin{equation}\label{pair}
\ln\frac{Z(V,T,N)}{Z^{(0)}(V,T,N)}\simeq-\frac{B(T)N(N-1)}{V}.
\end{equation}

This approximation and model~\eqref{Zev} agree to leading virial order in the thermodynamic limit. Equation~\eqref{Zev}, however, gives \(-BN^2/V\), formally including self-pairs. From Eq.~\eqref{pair}, the pressure is

\begin{equation}\label{Ppair}
P\simeq Tn+TB(T)n^2\left(1-\frac1N\right).
\end{equation}

At fixed density the difference between the two expressions at this order is \(-TB(T)n/V\). For example, at \(T=147\) MeV, \(B=-0.5\,\fm^3\), \(n=0.20\,\fm^{-3}\) and \(V=600\,\fm^3\), this correction is only \(+0.0245\,\unitp\), whereas the leading pressure is \(26.46\,\unitp\). The correction is small, but it is exactly of the order considered here.

\subsection{Chemical potential}

Now determine the chemical potential of the same system. The free energy is \(F=-T\ln Z\). For finite integer \(N\), the free-energy cost of adding one particle is \(F(N+1)-F(N)\). At large \(N\), it is convenient to use a derivative. Combining Stirling's formula \(\ln N!\simeq N\ln N-N\) with Eq.~\eqref{Zev} gives

\[F\simeq TN\left[\ln\frac{N}{g\varphi(m,T)[V-B(T)N]}-1\right].\]

The derivative of \(N\ln N-N\) is \(\ln N\). Differentiating \(-N\ln(V-BN)\) gives two terms, \(-\ln(V-BN)\) and \(BN/(V-BN)\). Hence

\begin{equation}\label{mu}
\begin{aligned}\mu_{\rm CE}&=\left(\frac{\partial F}{\partial N}\right)_{T,V}\\&=T\left[\ln\frac{n}{g\varphi(m,T)}-\ln(1-Bn)+\frac{Bn}{1-Bn}\right].\end{aligned}
\end{equation}

The subscript CE identifies the chemical potential derived from the canonical free energy. The last two terms each give \(Bn\) for \(|Bn|\ll1\). This gives the expression of Ref.~\cite{old},

\begin{equation}\label{muvir}
\mu_{\rm CE}\simeq T\left[\ln\frac{n}{g\varphi(m,T)}+2B(T)n\right].
\end{equation}

Consider its derivative. At fixed \(T,V\), only the particle number changes, and consequently

\begin{equation}\label{mud}
\frac{\partial\mu_{\rm CE}}{\partial N}\simeq\frac{T}{N}+\frac{2TB(T)}{V}=\frac{T}{N}[1+2B(T)n].
\end{equation}

Both terms matter. At fixed density both decrease as \(1/N\), and their ratio is \(2B(T)n\). The term \(T/N\) cannot be dropped merely because the particle number is large; in a dilute gas it is in fact the larger one.

\subsection{Grand partition function. Saddle point method}

So far the particle number has been fixed. To describe processes in which it varies, consider first the grand canonical ensemble with given \(T\), \(V\) and external chemical potential \(\mu\). The partition function contains contributions from all allowed particle numbers:

\begin{equation}\label{grand}
\mathcal Z(V,T,\mu)=\sum_{N\geq0}\e^{\mu N/T}Z(V,T,N)=\sum_{N\geq0}\e^{\Phi(N)}.
\end{equation}

The exponent is \(\Phi(N)=\mu N/T+\ln Z(V,T,N)=[\mu N-F(N)]/T\). Its maximum determines the most probable particle number. Suppose the maximum lies near a large value \(N^*\), far from the summation boundaries. Treating \(N\) as a continuous variable, differentiate \(\Phi(N)\):

\begin{equation}\label{saddle}
\begin{aligned}\Phi'(N)&=\frac{\mu-\mu_{\rm CE}(N)}{T},\\\Phi'(N^*)&=0\ \Longrightarrow\ \mu=\mu_{\rm CE}(N^*),\\\Phi''(N)&=-\frac1T\frac{\partial\mu_{\rm CE}}{\partial N}.\end{aligned}
\end{equation}

In Eq.~\eqref{grand}, \(\mu\) is the same for every summand. The equality \(\mu=\mu_{\rm CE}(N^*)\) holds at the maximum. Substituting \(\mu_{\rm CE}(N)\) for the external potential before differentiating would introduce a spurious term \(N\partial_N\mu_{\rm CE}/T\). Using Eq.~\eqref{mud}, the curvature of the maximum in the virial approximation is

\begin{equation}\label{curv}
-\Phi''(N^*)\simeq\frac{1+2B(T)n^*}{N^*},\qquad n^*=N^*/V.
\end{equation}

The maximum is stable if \(1+2B(T)n^*>0\); the sign of \(B(T)\) alone does not determine whether the saddle point method is applicable. Expand \(\Phi\) in powers of \(N-N^*\) and retain the quadratic term:

\[\Phi(N)\simeq\Phi(N^*)-\frac{(N-N^*)^2}{2\sigma_N^2},\qquad\sigma_N^2=-\frac1{\Phi''(N^*)}.\]

If \(\sigma_N\gg1\) and the summation boundaries are many \(\sigma_N\) away, the sum may be replaced by an integral and its limits extended to infinity. Integrating the Gaussian gives

\begin{equation}\label{gauss0}
\mathcal Z\simeq\e^{\Phi(N^*)}\sqrt{2\pi\sigma_N^2},\qquad\vv N\simeq\sigma_N^2.
\end{equation}

\fig{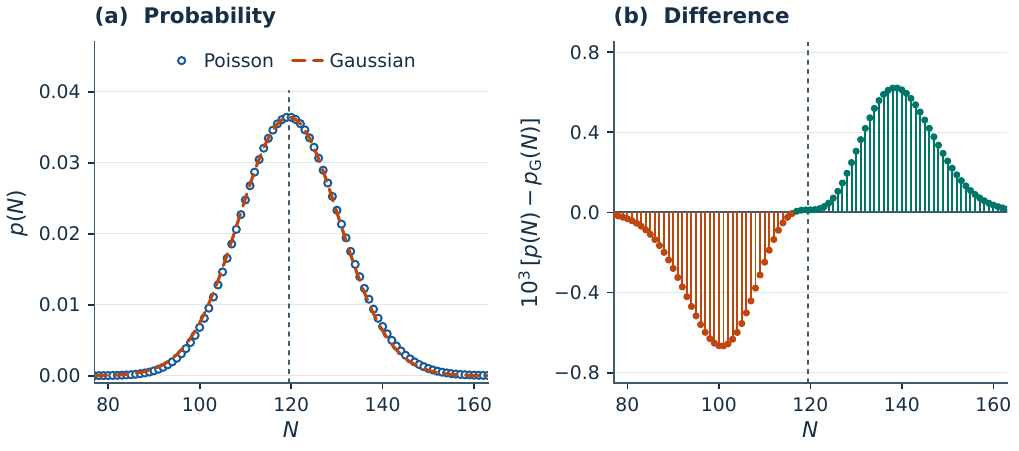}{Ideal gas with $\langle N\rangle=120$. (a) Poisson probabilities $p(N)$ and the Gaussian approximation $p_{\rm G}(N)$ at unit-spaced integers. The maximum and curvature of $\Phi(N)$ with $N!=\Gamma(N+1)$ fix the centre and width of the normalized Gaussian. (b) Their signed difference multiplied by $10^3$. The vertical line marks the saddle $N^*\simeq119.50$. The two Poisson modes are 119 and 120.}

Figure~\ref{fig:saddle} shows that the sum is dominated by many particle numbers around \(N^*\), not by the single term \(N=N^*\). The relative width generally decreases as \(N^*\) increases. In an ideal gas it is \(1/\sqrt{\langle N\rangle}\), or about 0.88\% for 13\,000 particles. This is a characteristic fluctuation scale, not an error estimate for the saddle point method. Near a critical point the curvature may become small even for large \(N\), making the quadratic expansion inadequate (Appendix~\ref{app:saddle}).

The density follows directly from the saddle condition. Substituting Eq.~\eqref{muvir} into the equality of chemical potentials in Eq.~\eqref{saddle} gives

\begin{equation}\label{density}
\begin{aligned}\ln\frac{n^*}{g\varphi(m,T)}&=\frac{\mu}{T}-2B(T)n^*,\\n^*&=g\varphi(m,T)\exp\left[\frac{\mu}{T}-2B(T)n^*\right].\end{aligned}
\end{equation}

This is a self-consistent equation for the density at the saddle. For brevity, denote the density of the corresponding ideal Boltzmann gas by \(z=g\varphi(m,T)\exp(\mu/T)\). Then \(n^*=z\exp(-2Bn^*)\). To leading order in density, one may substitute \(z\) for \(n^*\) in the small term in the exponent: \(n^*\simeq z-2Bz^2\). Thus the leading expressions for pressure, chemical potential and density in Ref.~\cite{old} are retained.

\subsection{Correction to density and pressure}

The finite-volume correction requires, besides the leading terms of Stirling's formula, the factor \(\sqrt{2\pi N}\). Write the two pair models in a common form:

\begin{equation}\label{model}
Z^{(s)}=Z^{(0)}\exp[-BN(N-s)/V],\qquad s=0,1.
\end{equation}

Here \(s=0\) corresponds to the \(N^2\) term, whereas \(s=1\) counts distinct pairs. Extract the leading exponential from the weight in the grand partition function:

\[\e^{\mu N/T}Z^{(s)}\simeq\frac{\exp\{N[1+\ln(Vz/N)]-BN^2/V+sBN/V\}}{\sqrt{2\pi N}}.\]

At the saddle, \(\ln(z/n^*)=2Bn^*\). The extensive part of the exponent is thus \(V[n^*+B(n^*)^2]\). Gaussian integration over \(N\) supplies \(\sqrt{2\pi N^*/[1+2Bn^*]}\), multiplied by the Stirling factor \(1/\sqrt{2\pi N^*}\). Taking the logarithm gives

\begin{equation}\label{gauss}
\begin{aligned}\ln\mathcal Z_s={}&V[n^*+B(n^*)^2]+sBn^*\\&-\frac12\ln(1+2Bn^*)+O(V^{-1}).\end{aligned}
\end{equation}

For \(B<0\) the unrestricted sum with a quadratic attractive term diverges. Equation~\eqref{gauss} is used only for convergent models with a stable interior maximum or a local branch with a physically justified cutoff. The same qualification applies to higher saddle point orders.

The mean density \(\bar n=\langle N\rangle/V\) differs from \(n^*\). To find it, differentiate Eq.~\eqref{gauss} with respect to \(\mu/T\). Equation~\eqref{density} directly gives

\[\frac{\partial n^*}{\partial(\mu/T)}=\frac{n^*}{1+2Bn^*}.\]

\begin{equation}\label{ng}
\begin{aligned}\bar n&=\frac1V\frac{\partial\ln\mathcal Z_s}{\partial(\mu/T)}\\&=n^*+\frac{Bn^*}{V}\left[\frac{s}{1+2Bn^*}-\frac1{(1+2Bn^*)^2}\right]+O(V^{-2}).\end{aligned}
\end{equation}

For \(s=1\), the two correction terms cancel to first order in \(B\). This can also be understood without the saddle point method: in an open ideal gas \(\langle N(N-1)\rangle=(Vz)^2\), so the first pair term in the logarithm of the partition function is \(-VBz^2\), with no volume-independent term. For \(B=0\) the model returns to the exact ideal-gas result. The next saddle point correction is given in Appendix~\ref{app:saddle}.

In a finite system one must distinguish \(P_\Omega=T\ln\mathcal Z/V\) from mechanical pressure, which describes the work associated with a volume change:

\begin{equation}\label{pressure}
P=T\left(\frac{\partial\ln\mathcal Z}{\partial V}\right)_{T,\mu}=P_\Omega+V\left(\frac{\partial P_\Omega}{\partial V}\right)_{T,\mu}.
\end{equation}

The two coincide in the thermodynamic limit. At fixed \(T,\mu\) and volume-independent \(B\), the term \(sBn^*-\ln(1+2Bn^*)/2\) in Eq.~\eqref{gauss} does not depend on \(V\). It contributes to \(P_\Omega\) but drops out of the mechanical pressure, so the distinction matters precisely for finite-volume effects.

\subsection{Finite particle reservoir}\label{sec:bath}

The preceding calculation describes a region that exchanges particles with a large reservoir at fixed chemical potential. In a fireball the situation is different: particles gained by region $A$ are lost by the remaining region $D$. First consider the simple case in which the total number $N_f$ of particles of one species is conserved. Let $V=V_A+V_D$, with $N$ particles in the first region and $N_f-N$ in the second. For now, neglect pair interactions across the dividing surface (Fig.~\ref{fig:pairs}). Each value of $N$ then has a weight given by the product of two canonical partition functions:

\begin{equation}\label{Zf}
Z_f(V,T,N_f)=\sum_{N=0}^{N_f}Z_A(V_A,T,N)Z_D(V_D,T,N_f-N).
\end{equation}

Consider how the reservoir chemical potential enters this expression. At fixed temperature and volume, $\dd F_D=\mu_D\dd N_D$, with $N_D=N_f-N$. Removing $N$ particles changes the reservoir free energy by $F_D(N_f-N)-F_D(N_f)$. In the continuous approximation,

\begin{equation}\label{int}
\begin{aligned}T\ln\frac{Z_D(N_f-N)}{Z_D(N_f)}&=F_D(N_f)-F_D(N_f-N)\\&=\int_0^N\mu_D(N_f-N^{\prime})\dd N^{\prime}.\end{aligned}
\end{equation}

For integer particle numbers the first equality is exact, and the integral becomes a sum of free-energy differences. If the chemical potential varies, the weight therefore contains an integral rather than the product $N\mu_D(N_f-N)$. A simple example shows the difference. Suppose that after transferring $N'$ particles the chemical potential is $\mu_D(N_f-N')=\mu_0-\beta N'$. The integral is $\mu_0N-\beta N^2/2$, whereas the product gives $\mu_0N-\beta N^2$. The quadratic coefficients differ by a factor of two. Since this term enters the exponent, it can shift the maximum.

Apply the saddle point method to Eq.~\eqref{Zf}. Now $\Phi(N)=-[F_A(N)+F_D(N_f-N)]/T$. In differentiating, note that $\partial N_D/\partial N=-1$:

\begin{equation}\label{bathcurv}
\begin{aligned}T\Phi'(N)&=\mu_D(N_f-N)-\mu_A(N),\\-T\Phi''(N)&=\frac{\partial\mu_A}{\partial N}+\frac{\partial\mu_D}{\partial N_D}.\end{aligned}
\end{equation}

At the maximum the chemical potentials of the two regions are equal, and both derivatives contribute to the width of the distribution. For equal virial coefficients in the two regions, substitution of Eq.~\eqref{mud} gives

\begin{equation}\label{bathvar}
\vv N\simeq\left[\frac{1}{N^*}+\frac{1}{N_f-N^*}+\frac{2B(T)}{V_A}+\frac{2B(T)}{V_D}\right]^{-1}.
\end{equation}

For uniform matter, denote the fraction of the selected volume by $x=V_A/V$. To leading order, $N^*=nxV$, $N_f-N^*=n(1-x)V$. Then

\begin{equation}\label{bathhom}
\vv N\simeq\frac{nVx(1-x)}{1+2B(T)n}.
\end{equation}

Without interactions the exact distribution is binomial: each of the $N_f$ particles lies in region $A$ with probability $x$. Its variance, $N_fx(1-x)$, agrees with Eq.~\eqref{bathhom} at $B=0$. If $x\to0$ at fixed $V_A$, the grand canonical result is recovered. At fixed $x$ the reservoir suppresses fluctuations even when both volumes are increased.

Compare the weight in Eq.~\eqref{Zf} with a trial weight in which the integral in Eq.~\eqref{int} is replaced by the product $N\mu_D(N_f-N)$. In the trial weight $\mu_D=\partial F_D/\partial N_D$ is evaluated without Stirling's formula, i.e. with the digamma function $\psi(N_D+1)$ instead of $\ln N_D$. For a classical test, take $T=147$ MeV, $B=-0.5\,\fm^3$, $V_A=600\,\fm^3$, $V_D=1800\,\fm^3$, and $N_f=480$. Use model~\eqref{model} with $s=1$. The sum includes all allowed integers $N$, so the results are independent of the accuracy of the saddle point approximation.

\tab{bath}{Comparison of two statistical weights at $N_f=480$. $P_A$ is the mean mechanical pressure of region $A$ under an independent change of its volume.}{\begin{tabular}{lrr}\toprule & Integral & Product \\ \midrule $\langle N\rangle$ &120.016&98.739\\ $\bar n_A$, fm$^{-3}$ &0.20003&0.16457\\ $P_A$, MeV/fm$^3$ &26.465&22.205\\ $\operatorname{Var}N$&112.45&75.29\\\bottomrule\end{tabular}}

With the product weight the density decreases by 17.73\%, the pressure by 16.09\% and the variance by 33.05\% (Table~\ref{tab:bath}). These numbers compare the two statistical weights only. The classical parameters do not describe an admissible ideal Bose gas at this density, since the required chemical potential would exceed the pion mass; the example is a test of the mathematical treatment.

\fig{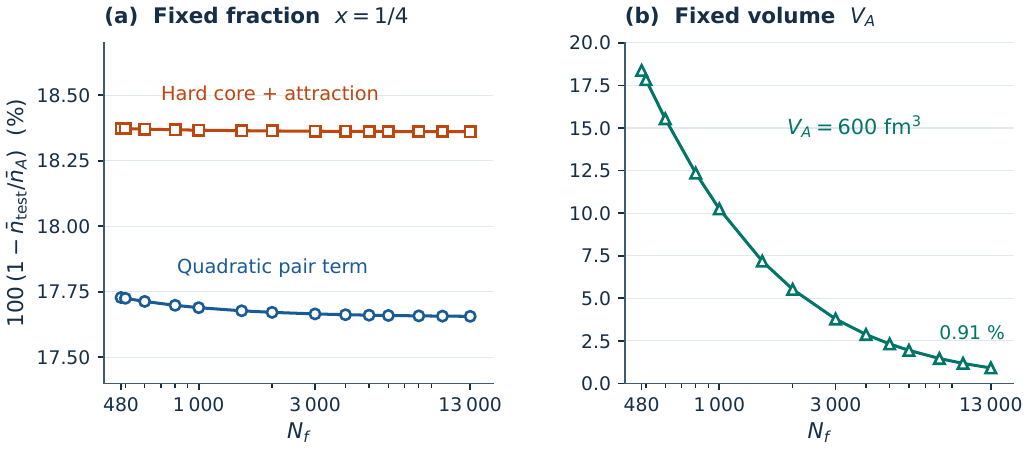}{Relative decrease in density when the integral of the reservoir chemical potential is replaced by a product. (a) At fixed $x=1/4$ the error persists in both models. (b) At fixed $V_A=600\,\fm^3$ it tends to zero in the model with a hard core and attraction. Both ordinates give percentages on different scales. The horizontal scales are logarithmic.}

Figure~\ref{fig:bath} compares two ways of increasing the system size. At fixed density and $x=1/4$, the quadratic pair model at $N_f=13000$ gives differences of 17.66, 16.04 and 33.01\%, respectively. If only $V_D$ increases while $V_A$ remains fixed, the reservoir gradually approaches an infinite one. The calculation in this limit uses a stabilized model with $b=1\,\fm^3$ and $a=220.5\,\MeV\,\fm^3$, which has the same $B=b-a/T=-0.5\,\fm^3$, since unrestricted quadratic attraction does not ensure convergence. At $N_f=13000$ the density difference is 18.36\% at fixed $x$ and 0.91\% at fixed $V_A$. The decisive quantity is therefore not only the particle number but also the fraction of the system that is selected.

\subsection{Effect of the outer fireball surface}\label{sec:edge}

So far $B(T)$ has not depended on the system size. A particle at the centre of the fireball is surrounded by other particles on all sides, whereas near the outer surface some of its potential partners are missing. This changes the pair integral. For simplicity, let the particle centres be uniformly distributed in a sphere of radius $R$. Its volume $V=4\pi R^3/3$ defines the density $n=N/V$. The sharp boundary approximates the extent of the hadronic matter. The core radius $R_0$ enters the minimum distance $d=2R_0$ between two centres. The next step is to average the pair function in Eq.~\eqref{B} over both centres~\cite{pore,kruger}.

\begin{equation}\label{BR0}
B_R(T)=\frac1{2V}\int_V\dd^3r_1\int_V\dd^3r_2\,[1-\e^{-U(|\mathbf r_1-\mathbf r_2|)/T}].
\end{equation}

\fig{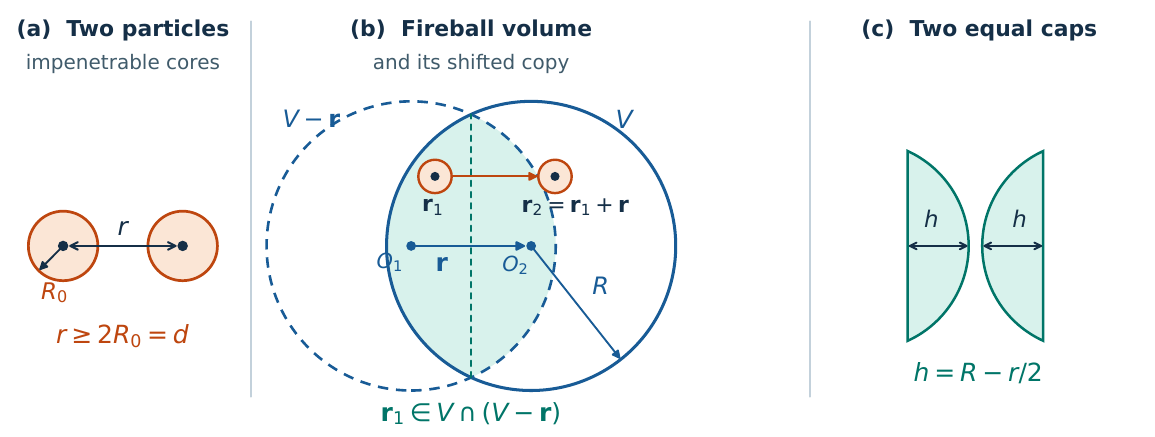}{Geometry of the pair integral. (a) Two particles with impenetrable cores of radius $R_0$ at a distance $r\geq 2R_0=d$. (b) The solid circle bounds a section of the fireball volume $V$ centred at $O_2$. The dashed circle shows the same section translated by $-\mathbf r$ to $O_1$. The shading marks the allowed positions of the first centre for this separation. The particle cores remain disjoint. (c) The intersection consists of two equal spherical caps of height $h=R-r/2$.}

Fix the vector $\mathbf r=\mathbf r_2-\mathbf r_1$ from the first centre to the second, as in Fig.~\ref{fig:overlap}(b). Both centres must lie in $V$. Thus

\[\mathbf r_1\in V,\qquad \mathbf r_2=\mathbf r_1+\mathbf r\in V,\qquad\text{hence}\qquad \mathbf r_1\in V\cap(V-\mathbf r).\]

The intersection of the two spheres consists of two caps of height $h=R-r/2$. The volume of one cap is $\pi h^2(R-h/3)$. Dividing twice this volume by $V$ gives the fraction of allowed positions for the first centre,

\[G_R(r)\equiv\frac{V_{\rm overlap}(r)}{V}=1-\frac{3r}{4R}+\frac{r^3}{16R^3},\qquad 0\le r\le 2R.\]

For $r>2R$ the fraction is zero. After angular integration, Eq.~\eqref{BR0} becomes

\begin{equation}\label{BR}
B_R(T)=2\pi\int_0^{2R}r^2[1-\e^{-U(r)/T}]\left(1-\frac{3r}{4R}+\frac{r^3}{16R^3}\right)\dd r.
\end{equation}

Why does the integral start at $r=0$ if two particles cannot approach closer than $d$? For $r<d$ the Boltzmann factor $\e^{-U(r)/T}$ is zero, so $1-\e^{-U(r)/T}=1$. This term counts configurations excluded from the ideal gas. For potential~\eqref{U} with $d<L\leq2R$, Eq.~\eqref{BR} takes the form

\begin{equation}\label{BRsplit}
\begin{aligned}B_R(T)={}&2\pi\int_0^d r^2G_R(r)\,\dd r\\&-2\pi(\e^{u/T}-1)\int_d^L r^2G_R(r)\,\dd r.\end{aligned}
\end{equation}

The first integral describes repulsion and the second attraction. As $R\to\infty$, $G_R\to1$ and Eq.~\eqref{well} is recovered. The integrals over powers of $r$ can be evaluated analytically. Appendix~\ref{app:pair} gives the result without expanding in $u/T$. In particular, $B_R(T)$ need not vanish at $B(T)=0$. Since attraction and repulsion act over different distances, the geometric factor reduces their contributions by different amounts.

The pressure follows by varying $V$ at fixed $T,N$ and fixed interaction parameters. Replacing $B$ by $B_R$ in Eq.~\eqref{pair} and differentiating with respect to $V$ gives

\[P=Tn+T\frac{N(N-1)}{V^2}\left[B_R-V\left(\frac{\partial B_R}{\partial V}\right)_T\right]+\cdots.\]

Since $V=4\pi R^3/3$, it follows that $V\partial_V B_R=(R/3)\partial_R B_R$. Finally,

\begin{equation}\label{PR}
\begin{aligned}P&\simeq Tn+Tn^2(1-1/N)C_R(T),\\C_R(T)&=B_R(T)-\frac R3\frac{\partial B_R(T)}{\partial R}.\end{aligned}
\end{equation}

For the potential in Fig.~\ref{fig:well} at $T=147$ MeV, $B=0$. Nevertheless, at $V=600\,\fm^3$ the radius $R=5.23224\,\fm$ gives $B_R=0.0331790\,\fm^3$ and $C_R=0.0441250\,\fm^3$. At $n=0.10\,\fm^{-3}$, the geometric pressure correction without the factor $1-1/N$ is $0.0649\,\unitp$. It decreases approximately as $1/R$, or $V^{-1/3}$, while the distinct-pair correction decreases faster. For so small an effect the third virial coefficient must also be checked. For this test potential $B_3=0.12470\,\fm^6$, giving $TB_3n^3=0.0183\,\unitp$. At large volumes this bulk term can exceed the geometric correction. The calculation therefore stops at first order in the pair function. Its accuracy is limited by the neglected many-particle terms.

\fig{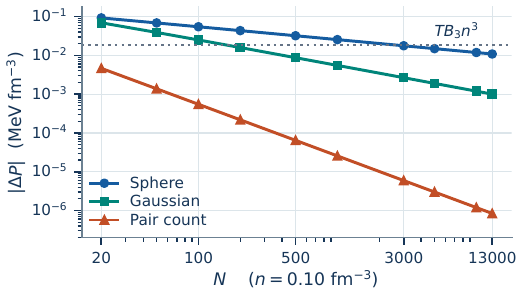}{Magnitudes of the geometric correction $Tn^2(C_R-B)$ for a sphere and the analogous correction for a smooth Gaussian profile, and of the pair-number term. Dotted line: bulk term $TB_3n^3$. $n=0.10\,\fm^{-3}$, $T=147$ MeV.}

Figure~\ref{fig:profile} shows how the result changes if the sharp surface is replaced by a smooth Gaussian density profile. In this case the overlap of the two profiles replaces the geometrical overlap in Eq.~\eqref{BR}.

The fireball has no material wall. For comparison, suppose a gas of identical hard spheres is confined in a spherical vessel of inner radius $R_{\rm wall}$. Only for this vessel is the accessible radius $R=R_{\rm wall}-R_0$. If the wall merely restricts the positions of the centres, the free energy $F$ depends on $V_{\rm wall}=4\pi R_{\rm wall}^3/3$ through $V$. With $R_0$ fixed, the pressure on the wall is
\[
 P_{\rm wall}=-\left(\frac{\partial F}{\partial V_{\rm wall}}\right)_{T,N}
 =P\,\frac{\dd V}{\dd V_{\rm wall}}
 =P\left(\frac{R}{R_{\rm wall}}\right)^2 .
\]
For particles of different radii each species has its own accessible region. A single shift of the radius would then be insufficient.

\section{Two-component van der Waals gas}\label{sec:two}

Now consider a gas of two particle species. Let $N_1,N_2$ be their numbers, $n_i=N_i/V$ their densities, and $g_i\varphi(m_i,T)$ their one-particle integrals. Interactions can occur between particles of the first species, between those of the second, and between different species. Denote the pair potential by $U_{ij}(r)=U_{ji}(r)$. Following the notation of Refs.~\cite{gkk,old}, introduce

\begin{equation}\label{Bij}
B_{ij}(T)=\frac12\int[1-\e^{-U_{ij}(r)/T}]\dd^3r,\quad B_{ij}=B_{ji}.
\end{equation}

Let $R_{0i}$ be the core radius and $R_i$ the radius parameter for attraction of species $i$. In the square-well model $d_{ij}=R_{0i}+R_{0j}$ and $L_{ij}=R_i+R_j$. Equation~\eqref{well} gives $b_{ij}=2\pi d_{ij}^3/3$, $c_{ij}=2\pi L_{ij}^3/3$, and $a_{ij}=u_{ij}(c_{ij}-b_{ij})$ in the linear approximation. For different species there are $N_1N_2$ mixed pairs; unlike same-species pairs, this number is not divided by two. Hence Eq.~\eqref{pair} generalizes to

\begin{equation}\label{twop}
\begin{aligned}\ln\frac{Z(V,T,N_1,N_2)}{Z^{(0)}(V,T,N_1)Z^{(0)}(V,T,N_2)}\simeq-\frac1V\big[& B_{11,R}N_1(N_1-1)\\&+2B_{12,R}N_1N_2+B_{22,R}N_2(N_2-1)\big].\end{aligned}
\end{equation}

Here $B_{ij,R}$ are calculated from Eq.~\eqref{BR} with potentials $U_{ij}$ in the same region of radius $R$ for both species. If edge effects and terms of order $1/N_i$ are small, the free energy becomes

\[\frac{F}{VT}=\sum_{i=1}^2 n_i\left[\ln\frac{n_i}{g_i\varphi(m_i,T)}-1\right]+B_{11}n_1^2+2B_{12}n_1n_2+B_{22}n_2^2.\]

Differentiate $F$ with respect to volume at fixed $N_1,N_2$ to obtain pressure. The chemical potential of the first species is obtained by differentiating with respect to $N_1$ at fixed $N_2$, and conversely. Thus

\begin{equation}\label{twobulk}
\begin{aligned}P/T&=n_1+n_2+B_{11}n_1^2+2B_{12}n_1n_2+B_{22}n_2^2,\\\mu_1/T&=\ln\frac{n_1}{g_1\varphi(m_1,T)}+2B_{11}n_1+2B_{12}n_2,\\\mu_2/T&=\ln\frac{n_2}{g_2\varphi(m_2,T)}+2B_{22}n_2+2B_{12}n_1.\end{aligned}
\end{equation}

To investigate isotherms at higher densities it is convenient to return to the excluded-volume treatment of Ref.~\cite{gkk}. Unlike the physical pair coefficient $b_{12}=b_{21}$, the quantities $\widetilde b_{12}$ and $\widetilde b_{21}$ describe how much of the available volume of one species is excluded by particles of the other. In this model,

\begin{equation}\label{btilde}
\widetilde b_{ij}=\frac{2b_{ii}b_{ij}}{b_{ii}+b_{jj}},\qquad \widetilde b_{12}+\widetilde b_{21}=2b_{12}.
\end{equation}

Introduce the available volumes $V_1=V-b_{11}N_1-\widetilde b_{21}N_2$ and $V_2=V-b_{22}N_2-\widetilde b_{12}N_1$. These are available volumes for the two species, not two separate regions of the fireball. Use the following phenomenological partition function:

\begin{equation}\label{Ztwo}
Z=\frac{[g_1\varphi(m_1,T)V_1]^{N_1}[g_2\varphi(m_2,T)V_2]^{N_2}}{N_1!N_2!}\exp\left[\frac{a_{11}N_1^2+2a_{12}N_1N_2+a_{22}N_2^2}{VT}\right].
\end{equation}

The model is applicable only when $V_1>0$ and $V_2>0$. The attractive term in Eq.~\eqref{Ztwo} has the phenomenological $N_i^2$ form; for distinct-pair corrections, the diagonal terms must separately be replaced by $N_i(N_i-1)$. Differentiating $\ln Z$ with respect to $V$ gives the pressure:

\begin{equation}\label{Ptwo}
\begin{aligned}P={}&\frac{Tn_1}{1-b_{11}n_1-\widetilde b_{21}n_2}+\frac{Tn_2}{1-b_{22}n_2-\widetilde b_{12}n_1}\\&-a_{11}n_1^2-2a_{12}n_1n_2-a_{22}n_2^2.\end{aligned}
\end{equation}

Obtain the chemical potential from the same partition function. For example, differentiation with respect to $N_1$ must include both available volumes: $\partial_{N_1}V_1=-b_{11}$, $\partial_{N_1}V_2=-\widetilde b_{12}$. Stirling's formula then gives

\begin{equation}\label{mutwo}
\begin{aligned}\mu_1={}&T\left[\ln\frac{N_1}{g_1\varphi(m_1,T)V_1}+\frac{b_{11}N_1}{V_1}+\frac{\widetilde b_{12}N_2}{V_2}\right]\\&-2a_{11}n_1-2a_{12}n_2.\end{aligned}
\end{equation}

The expression for $\mu_2$ follows by interchanging indices $1$ and $2$. Expanding Eqs.~\eqref{Ptwo} and \eqref{mutwo} at low density recovers Eq.~\eqref{twobulk} with $B_{ij}=b_{ij}-a_{ij}/T$. To reproduce the full classical square-well coefficient rather than its linear approximation, use $a_{ij}(T)=T[b_{ij}-B_{ij}(T)]$. In that case, derivatives of $a_{ij}(T)$ must also be included when calculating entropy and energy.

In the grand canonical ensemble one now sums over two particle numbers. The exponent is $\Phi(N_1,N_2)=(\mu_1N_1+\mu_2N_2-F)/T$. At the saddle both first derivatives vanish. Fluctuations require three second derivatives: two diagonal and one mixed. The mixed derivative describes how the chemical potential of one species changes with the number of particles of the other. The general calculation of these fluctuations is given in Section~\ref{sec:multi}, after the mesonic and nucleonic gases.

\section{Mesonic fireball with variable particle number}

Mesons constitute a large fraction of the particles produced at the beginning of the hadronic stage in high-energy collisions. In Ref.~\cite{old} this component was described by a gas of $\pi^0$ and $\pi^+$. In this section $n_0$ denotes the density of neutral pions. In the same model, take $T=147$ MeV, $n_+=2n_0$, and repulsive radius parameters $R_{0+}=0.46$ fm and $R_{00}=0.01$ fm. For the hard core, Eq.~\eqref{Bij} gives $b_{++}=1.63088\,\fm^3$. Positivity of the available volume for charged pions requires

\begin{equation}\label{pole}
n_0<\frac1{2b_{++}+\widetilde b_{0+}}=0.30658\,\fm^{-3}.
\end{equation}

Figure~\ref{fig:pi} shows the isotherm given by Eq.~\eqref{Ptwo} up to this limit. For illustration, take $L_{+0}=1$ fm, $u_{+0}=90$ MeV, no attractive terms for identical species, and the linear approximation for $a_{+0}$. The classical ideal gas has $P_{\rm id}=3Tn_0=441n_0$ in MeV fm$^{-3}$ when $n_0$ is expressed in fm$^{-3}$, i.e.\ a straight line in Fig.~\ref{fig:pi}(a). For the virial approximation, Eq.~\eqref{twobulk} gives $P/T=3n_0+(B_{00}+4B_{0+}+4B_{++})n_0^2$. With the full classical square-well coefficient from Eq.~\eqref{well}, $B_{0+}=-1.36776\,\fm^3$, while $B_{++}=1.63088\,\fm^3$ and $B_{00}=1.6755\cdot10^{-5}\,\fm^3$. The attraction between different pion species largely compensates the repulsion between charged pions. Thus $P_{\rm vir}=441n_0+154.715n_0^2$; at $n_0=0.10\,\fm^{-3}$ the pressure is only 3.5\% above the ideal-gas value. These small differences are best seen in the ratio $P/P_{\rm id}$, Fig.~\ref{fig:pi}(b). If Eq.~\eqref{Ptwo} itself is expanded to second order in density, with $B_{ij}=b_{ij}-a_{ij}/T$, then $B_{0+}=-0.93171\,\fm^3$ and $P_{\rm vir}^{\rm lin}=441n_0+411.117n_0^2$. This is the low-density expansion of the plotted excluded-volume model; the other virial curve uses the unexpanded Boltzmann factor of the pair potential. This cancellation gives no bound on higher virial terms. Neither quadratic expression is reliable near the pole.

\fig{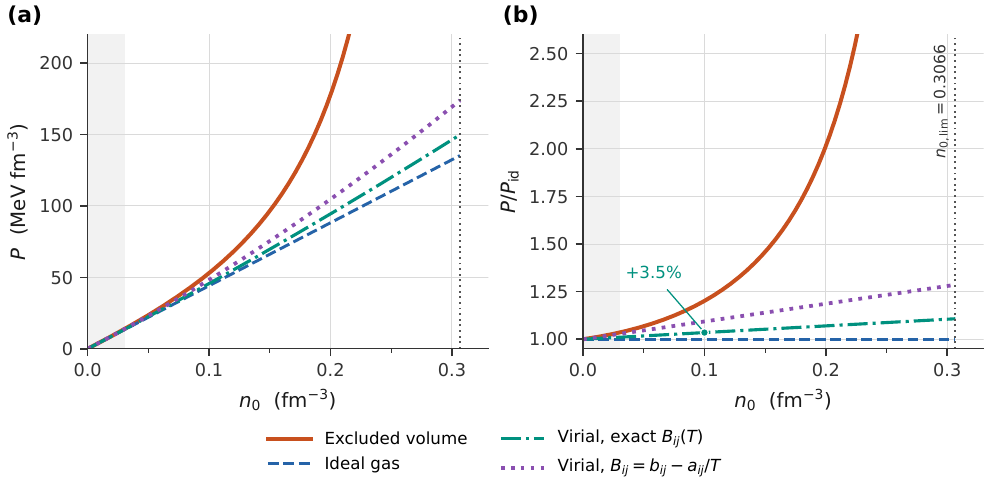}{Pressure of the meson mixture at $T=147$ MeV and $n_+=2n_0$. (a) Pressure; (b) ratio to the ideal-gas pressure; the point marks $n_0=0.10\,\fm^{-3}$. Solid orange: Eq.~\eqref{Ptwo}; blue dashed: classical ideal gas; green dash-dotted: second virial approximation with full classical $B_{ij}(T)$; purple dotted: second-order expansion of Eq.~\eqref{Ptwo} with $B_{ij}=b_{ij}-a_{ij}/T$. Vertical dotted line: available-volume limit. Grey shading indicates $n_0<n_{0,\rm lim}/10$ (an illustrative small excluded-volume fraction, not a proof of convergence). The virial curves at higher densities are formal extrapolations.}

As the density increases, the volume available to charged pions shrinks and the pressure rises sharply near the pole, where the dilute-gas description no longer applies. For comparison, with zero chemical potentials, $V=600\,\fm^3$ and a well depth of 90 MeV, summation in the same two-component model gives $n_0=0.03728$, $n_+=0.03310\,\fm^{-3}$, and $P=10.30\,\unitp$. The imposed ratio $n_+=2n_0$ therefore does not follow from these equilibrium conditions. Nor does the electric neutrality of the $\pi^0$ determine its strong-interaction radius.

The numerical pion calculations use $m_{\pi^\pm}=139.57$ MeV, $m_{\pi^0}=134.98$ MeV and $\hbar c=197.3269804\,\MeV\,\fm$. The nine-species check uses $m_N=938.92$ MeV and $m_K=493.68$ MeV; the separate symmetric nuclear-matter example uses the rounded $m_N=938.9$ MeV. Each numerical example uses one of these sets consistently.

\subsection{Exact electric charge conservation}

To describe pion production and absorption, all three charge states, $\pi^+$, $\pi^0$ and $\pi^-$, must be included. In chemical equilibrium their chemical potentials are determined by electric charge: $\mu_+=\mu_Q$, $\mu_-=-\mu_Q$, $\mu_0=0$. After chemical freeze-out a common effective pion chemical potential may describe an approximately conserved yield; it is unrelated to the baryon chemical potential. The vacuum lifetime of the neutral pion, about $8.43\cdot10^{-17}$ s~\cite{pdg}, exceeds the fireball lifetime by many orders of magnitude, so pion decays play no role during the evolution of the fireball.

Let the total electric charge of the fireball be zero. For clarity, first neglect interactions and quantum exchange. Then $N_+=N_-=k$, but $k$ may be any non-negative integer. The number of neutral pions is not fixed either. Denote $y=V\varphi(m_+,T)$ and $y_0=V\varphi(m_0,T)$; pions have spin zero. The partition function is

\begin{equation}\label{pion}
\begin{aligned}Z_{Q=0}&=\sum_{N_0=0}^\infty\frac{y_0^{N_0}}{N_0!}\sum_{k=0}^\infty\frac{y^{2k}}{(k!)^2}\\&=\e^{y_0}I_0(2y).\end{aligned}
\end{equation}

Here $I_0$ is a modified Bessel function of the first kind. Differentiation with respect to $\ln y$ gives the mean number of charged pions:

\begin{equation}\label{pionmean}
\langle N_++N_-\rangle=y\frac{\partial\ln Z_{Q=0}}{\partial y}=2y\frac{I_1(2y)}{I_0(2y)}.
\end{equation}

At $T=147$ MeV and $V=600\,\fm^3$, the total mean pion number is 62.12 instead of 62.62 in an open gas. The example shows how charge can be conserved exactly without fixing the number of hadrons. It also shows that thousands of pions cannot be placed in such a small volume if the gas is to remain dilute.

\subsection{Quantum statistics of mesons}

Several bosons can occupy the same quantum state, which enhances the occupation of low-energy states relative to the Boltzmann distribution; for fermions the Pauli principle reduces it. First consider an ideal quantum gas. Introduce $\eta=+1$ for bosons and $\eta=-1$ for fermions, and the activity $\lambda=\exp(\mu/T)$. The momentum distribution is $[\lambda^{-1}\exp(E/T)-\eta]^{-1}$. Expanding it in powers of activity and integrating gives

\begin{equation}\label{quantum}
\begin{aligned}n&=g\sum_{l=1}^{\infty}\eta^{l-1}\lambda^l\varphi(m,T/l),\\P/T&=g\sum_{l=1}^{\infty}\frac{\eta^{l-1}}l\lambda^l\varphi(m,T/l).\end{aligned}
\end{equation}

To find the statistical correction to the virial coefficient, retain the first two terms. From the first equation $\lambda=n/[g\varphi(m,T)]+O(n^2)$. Subtract the density from the second equation: $P/T-n=-\eta g\lambda^2\varphi(m,T/2)/2+O(\lambda^3)$. Hence

\begin{equation}\label{Bstat}
B_2^{\rm stat}(T)=-\eta\frac{\varphi(m,T/2)}{2g\varphi^2(m,T)}.
\end{equation}

The correction is negative for bosons and positive for fermions. In the nonrelativistic limit, with thermal wavelength $\lambda_T=\hbar c\sqrt{2\pi/(mT)}$, it is $B_2^{\rm stat}=-\eta\lambda_T^3/(2^{5/2}g)$; in the massless limit it is $B_2^{\rm stat}=-\eta\pi^2(\hbar c)^3/(16gT^3)$. In a dilute gas the effect can be estimated by adding the statistical coefficient to the classical pair coefficient. The sum is, however, not the full quantum virial coefficient of an interacting gas. The latter requires phase shifts and bound states, as in the $S$-matrix treatment~\cite{dmb}. Equation~\eqref{Bstat} must not be added to pressure if the full quantum distribution has already been included.

At 147 MeV and $\mu_Q=0$, the Bose correction to the Boltzmann density of charged pions is 9.9\%. For three ideal pion components in an open ensemble the pressure increases from 15.34 to 16.06 MeV/fm$^3$. This effect is much larger than the geometric correction in this example. In a real pion gas the interaction must also be specified separately for each scattering channel. The contributions of isoscalar attraction and isotensor repulsion are known to nearly cancel~\cite{cancel,cfd}; for charge correlations such a cancellation is not universal. Appendix~\ref{app:pair} gives a test result based on phase shifts.

Consider a pion gas in chemical equilibrium during cooling. To compare systems of different sizes, choose the initial volume $V_i$ at $T_i=155$ MeV so that the mean multiplicity of the open Bose gas is $N_i=V_i n_\pi^{\rm open}(T_i)=20$, 100 or 13\,000. All chemical potentials vanish. At each temperature set $V(T)s_\pi^{\rm open}(T)=V_i s_\pi^{\rm open}(T_i)$, where $s_\pi^{\rm open}$ is the entropy density of the same gas. At this volume the charge is fixed at $Q=0$. The entropy condition defines the reference volumes. The projected system can have a different entropy.

\fig{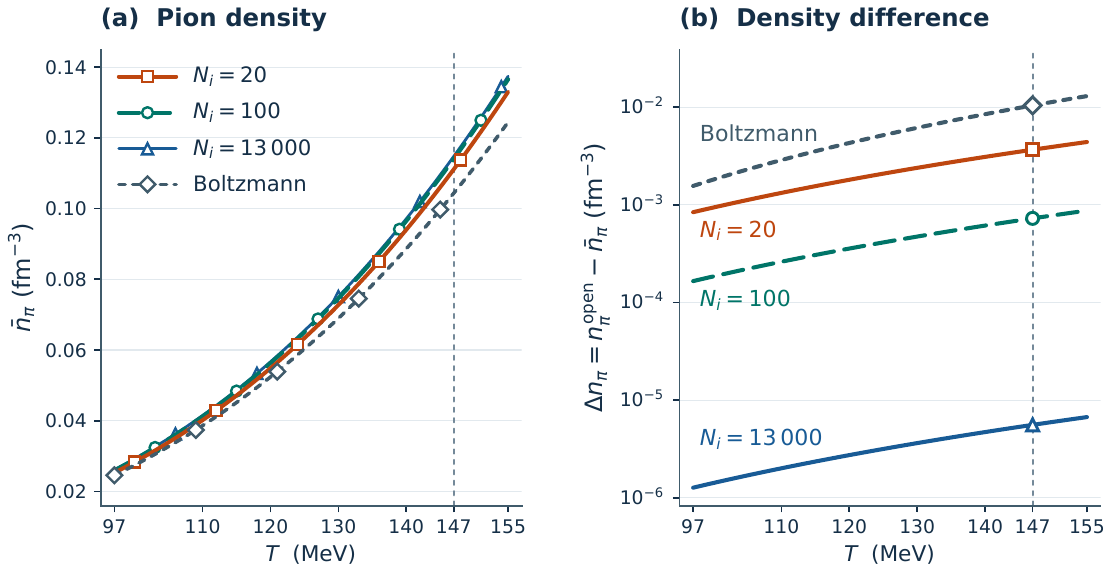}{Cooling from 155 to 97 MeV, read from right to left. (a) Total pion density for three Bose gases with $Q=0$ and for an open Boltzmann gas. (b) Density deficit relative to the open Bose gas at the same $T$, on a logarithmic scale. The three $N_i$ curves isolate the charge constraint. The Boltzmann curve isolates quantum statistics. The vertical line marks 147 MeV.}\FloatBarrier

At 147 MeV, $n_\pi^{\rm open}=0.11479\,\fm^{-3}$. Exact charge conservation reduces this density by 3.19\%, 0.633\% and 0.00486\%, respectively. For $N_i=13\,000$ the difference is only \mbox{$5.58\times10^{-6}\,\fm^{-3}$}, which explains why the curves nearly coincide in Fig.~\ref{fig:cooling}(a). Replacing Bose by Boltzmann statistics in the open gas reduces the density by 9.07\%.

For $N_i=13\,000$, the volumes at 155, 147 and 97 MeV are 94\,599, 112\,233 and 450\,438 fm$^3$. The mean pion numbers at $Q=0$ are 12\,999, 12\,882 and 11\,773. This sequence illustrates equilibrium expansion. After chemical freeze-out the yields would follow a different trajectory.

\section{Baryonic component of the fireball}\label{sec:baryon}

Now consider a gas of protons and neutrons. It describes the baryonic sector, or baryon-rich matter, rather than a system from which all pions have disappeared. In general antinucleons must also be included, since the conserved quantity is $N_p+N_n-N_{\bar p}-N_{\bar n}$, not the total nucleon number. At large positive $\mu_B$ antibaryons are suppressed; at small $\mu_B$ they cannot be neglected. In the following discussion of nuclear matter $n_0=0.16\,\fm^{-3}$ denotes the saturation density of symmetric matter.

At the SIS18 accelerator the HADES experiment studied Au+Au collisions (the 40\% most central events) at a beam kinetic energy $E_{\rm lab}/A=1.23$ GeV on a fixed target. Neglecting nuclear binding and the proton--neutron mass difference, the centre-of-mass energy of a nucleon pair is
\begin{equation}\label{eq:beamenergy}
 \sqrt{s_{NN}}=\sqrt{4m_N^2+2m_N E_{\rm lab}/A}\simeq 2.42\ \mathrm{GeV}.
\end{equation}
The slope of the excess dielectron spectrum corresponds to a temperature of $71.8\pm2.1$ MeV. The spectrum samples different stages of the collision, weighted by the emission rate. Transport calculations give a maximum density of about $3n_0$ during compression~\cite{hadesT}. The hadron yields address a different question. At the same beam energy, a statistical analysis of these yields admits two chemical freeze-out solutions, $T\simeq47$ MeV with $n_B\simeq0.01\,\fm^{-3}$ and $T\simeq70$ MeV with $n_B\simeq0.22\,\fm^{-3}$~\cite{hadesfit}. The numerical proximity of the second temperature to the dielectron slope does not identify the two stages.

At beam energies from several hundred MeV to 1--2 GeV per nucleon, transport analyses of collective flow and particle production probe densities of order $2n_0$--$3n_0$ during compression~\cite{hicdense}. At lower energies INDRA studied fragmentation in central $^{129}$Xe+$^{\rm nat}$Sn collisions at 32--50 MeV per nucleon~\cite{indra}. These reactions probe excited nuclei and the liquid--gas region of nuclear matter. Figure~\ref{fig:regimes} below illustrates why beam energy alone fixes neither the temperature nor the density of the matter under consideration.

In baryon-rich systems the proton fraction matters. For two gold nuclei the initial charge-to-baryon ratio is $79/197\simeq0.401$, whereas cold neutron-star matter is neutron rich and in weak-interaction equilibrium. On collision time scales weak reactions do not establish beta equilibrium, and the composition is constrained by baryon number, electric charge and, to the accuracy of strong interactions, net strangeness. The finite-volume method below applies in each regime with the corresponding constraints. The example at 97 MeV that follows is kept as a link to the earlier fireball model and is not a fit to HADES data.

As in Ref.~\cite{old}, take $T=97$ MeV, $n_p/n_n=82/126$, $R_{0p}=0.50$ fm, $R_{0n}=0.05$ fm, $L_{pn}=1.50$ fm and $u_{pn}=10$ MeV. These are effective model parameters, not physical nucleon radii. A useful comparison is symmetric nuclear matter, for which Ref.~\cite{fermi} proposed $a=329\,\MeV\,\fm^3$ and $b=3.42\,\fm^3$.

\subsection{Accounting for the Pauli principle}

For nucleons the statistical contribution~\eqref{Bstat} is positive. In a dilute gas it acts like repulsion, although its origin is different: identical fermions cannot occupy the same quantum state. At higher densities the second statistical virial coefficient is insufficient~\cite{fed,shabal}. Use the full ideal Fermi-gas pressure $P_F(T,\nu)$, where $\nu$ is its auxiliary chemical potential:

\begin{equation}\label{PF}
P_F(T,\nu)=\frac{gT}{2\pi^2(\hbar c)^3}\int_0^\infty p^2\ln[1+\e^{(\nu-\sqrt{p^2+m^2})/T}]\dd p.
\end{equation}

In symmetric nucleon matter, $g=4$; the nucleon mass is taken as $m_N=938.9$ MeV. With excluded volume, particles occupy the available volume $V-bN$, so its density is $n_{\rm av}=n/(1-bn)$. Let $f_F(T,n_{\rm av})$ be the free-energy density of the ideal Fermi gas. The full free energy in the model of Ref.~\cite{fermi} is $F=(V-bN)f_F(T,n_{\rm av})-aN^2/V$. Differentiating with respect to $V$ and $N$ gives

\begin{equation}\label{fd}
\begin{aligned} n_{\rm av}&=\frac{\partial P_F(T,\nu)}{\partial\nu},\\P&=P_F(T,\nu)-an^2,\\\mu_B&=\nu+bP_F(T,\nu)-2an.\end{aligned}
\end{equation}

For example, at $T=97$ MeV and $n=0.10\,\fm^{-3}$, the calculation gives $P=11.78\,\unitp$ and $\mu_B=737.7$ MeV. For the same $a,b,T,n$ the classical pressure is $11.45\,\unitp$, so the quantum correction raises the pressure by about 2.9\%.

\fig{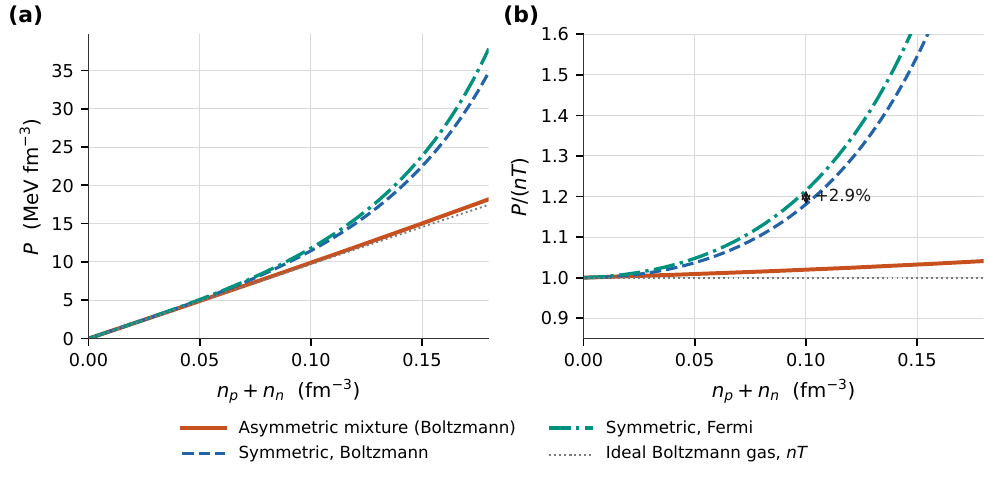}{Nucleon-matter isotherms at 97 MeV: (a) pressure; (b) pressure divided by the ideal Boltzmann value $nT$. Solid: asymmetric mixture (Boltzmann statistics); dashed and dash-dotted: symmetric matter with Boltzmann and Fermi statistics; dotted: ideal Boltzmann gas. The arrow marks the quantum correction of 2.9\% at $n=0.10\,\fm^{-3}$.}

To separate the effect of the Pauli principle, compare the two curves for symmetric matter in Fig.~\ref{fig:pn}. Only the statistics changes. For the asymmetric mixture both the composition and the interaction parameters change.

\subsection{Liquid--gas transition in nuclear matter}

At lower temperature the competition between attraction and repulsion can produce a transition between nuclear gas and liquid. In the thermodynamic limit the two phases coexist at equal $T,P,\mu_B$. The boundary of mechanical instability of uniform matter is given by $(\partial P/\partial n)_T=0$. At the critical point the second density derivative also vanishes. For the classical equation $P=nT/(1-bn)-an^2$, the two conditions give $n_c=1/(3b)$ and $T_c=8a/(27b)$. For the Fermi gas in Eq.~\eqref{fd}, they are solved numerically.

\fig{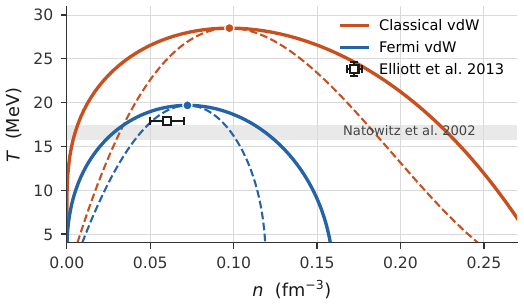}{Coexistence boundaries (solid lines) and mechanical instability boundaries (dashed lines) for classical and quantum (Fermi) symmetric nuclear matter with $a=329\,\MeV\,\fm^3$, $b=3.42\,\fm^3$. Dots: critical points in the thermodynamic limit. Open square: critical point extracted from fragment-emission data~\cite{elliott}; grey band: critical temperature inferred from limiting temperatures of nuclei~\cite{natowitz}.}

Figure~\ref{fig:nuclear} shows that the Pauli principle changes the critical parameters substantially: $T_c=19.69$ MeV, $n_c=0.0723\,\fm^{-3}$ and $P_c=0.525\,\unitp$, instead of 28.50 MeV, $0.0975\,\fm^{-3}$ and $1.04\,\unitp$ in the classical model. This reproduces the known result of Ref.~\cite{fermi}. The same figure compares the critical point with indirect empirical estimates for bulk symmetric matter: $T_c=17.9\pm0.4$ MeV, $n_c=0.06\pm0.01\,\fm^{-3}$ and $P_c=0.31\pm0.07\,\unitp$ from fragment-emission data~\cite{elliott}, and $T_c=16.6\pm0.86$ MeV from limiting temperatures of heavy nuclei~\cite{natowitz}. The Fermi model exceeds the first estimate of $T_c$ by about 2 MeV and gives 1.7 times the inferred pressure. The classical model overestimates $T_c$ by more than 10 MeV.

The parameters $a$ and $b$ of Ref.~\cite{fermi} are fixed by the nuclear ground state. At $T=0$ the calculation gives the saturation density $0.1598\,\fm^{-3}$ and the binding energy $E/A=-16.00$ MeV (Fig.~\ref{fig:saturation}). The curvature of the binding-energy curve, however, corresponds to the incompressibility $K_0=9(\partial P/\partial n)_{T=0}=762$ MeV at saturation, about three times the value $K_0=240\pm20$ MeV adopted here from analyses of isoscalar giant monopole resonances, mainly in doubly magic nuclei~\cite{garg}. The van der Waals model with Fermi statistics is therefore too stiff near saturation; this limits its use for quantities governed by the compressibility, such as the fluctuations discussed below.

\fig{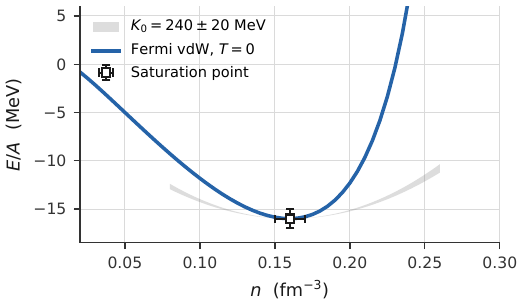}{Energy per nucleon of symmetric nuclear matter at $T=0$ in the van der Waals model with Fermi statistics (same $a,b$ as in Fig.~\ref{fig:nuclear}). Square: illustrative rectangle around the conventional saturation point (not a confidence interval), $n_0=0.16\pm0.01\,\fm^{-3}$, $E/A=-16\pm1$ MeV; grey band: parabolas $E/A=-16\,\MeV+K_0(n-n_0)^2/(18n_0^2)$ with $K_0=240\pm20$ MeV~\cite{garg}.}

The excluded-volume expression~\eqref{fd} requires $bn<1$, i.e. $n<1/b=0.2924\,\fm^{-3}=1.83n_0$ for the chosen $b$, which is already below twice saturation. The model therefore cannot be continued unchanged to the compressed stage of Au+Au collisions. There, for example, the FOPI analysis of elliptic flow in Au+Au at $0.4$--$1.5$ GeV per nucleon constrains the equation of state around $2n_0$ through transport calculations and gives $K_0=190\pm30$ MeV~\cite{fopi}; this is an indirect constraint rather than a direct measurement of the equilibrium pressure at a known temperature.

Keep Eq.~\eqref{fd} as a reference and consider a simple density-dependent interaction of Skyrme mean-field type. Density-dependent extensions of real-gas models have been studied in Refs.~\cite{realgas,ddvdw}. Here the free Fermi-gas term is taken at the physical density, and the excluded-volume and attractive terms are replaced together rather than supplemented by another interaction. With $u=n/n_0$, write the free-energy density as
\begin{equation}\label{eq:softf}
 f(T,n)=f_F(T,n)+n[A u+C u^\gamma].
\end{equation}
In the central calibration, the constants $A<0$ and $C>0$ have the dimension of energy, and $\gamma>1$. The first term describes attraction, the second the repulsion that grows faster with density. Let $\nu$ denote the ideal-gas chemical potential. Differentiation with respect to density gives the chemical potential, pressure and inverse susceptibility,
\begin{equation}\label{eq:softP}
\begin{aligned}
 \mu_B &=\nu+2A u+(\gamma+1)C u^\gamma,\\
 P&=P_F+n(Au+\gamma C u^\gamma),\\
 \chi^{-1}&=\chi_F^{-1}+\frac{2A+\gamma(\gamma+1)C u^{\gamma-1}}{n_0}.
\end{aligned}
\end{equation}
Here $\chi_F=\partial n/\partial\nu$ is evaluated from the full Fermi distribution at the given $T,n$. This form has no excluded-volume pole. Equation~\eqref{eq:softf} is an effective description around and above saturation, not a virial derivation: for $\gamma>1$ the interaction part of the second virial coefficient at fixed nonzero $T$ would be $A/(n_0T)$ instead of $b-a/T$, and the power $\gamma+1$ is not generally an integer. The dilute hadronic gas in Sections 2--4 is therefore left unchanged.

The coefficients $A,C,\gamma$ follow from the conditions for cold symmetric matter at $n_0=0.16\,\fm^{-3}$: $E/A=-16$ MeV (rest mass subtracted), $P(n_0)=0$ and $K_0=9n_0/\chi(n_0)=240$ MeV. The first two conditions fix $A+C$ and $A+\gamma C$, and the third fixes $\gamma$. The solution is $A=-104.652$ MeV, $C=66.845$ MeV and $\gamma=1.35102$. Repeating the calibration at $K_0=220$ and 260 MeV tests the sensitivity to the incompressibility. The saturation conditions now determine the functional completely. The values of $T_c$, $n_c$ and $P_c$ therefore follow without any fit to critical-point data.

\tab{softcrit}{Liquid--gas critical parameters of symmetric matter for the two reference vdW models and the density-dependent functional~\eqref{eq:softf}. The final row is an indirect empirical estimate from fragment-emission data~\cite{elliott}.}{\begin{tabular}{lrrrr}\toprule
 Model & $K_0$ (MeV)& $T_c$ (MeV)&$n_c$ (fm$^{-3}$)&$P_c$ (MeV fm$^{-3}$)\\\midrule
 Boltzmann vdW & -- &28.50&0.0975&1.04\\
 Fermi vdW &762&19.69&0.0723&0.525\\
 Eq.~\eqref{eq:softf}&220&16.45&0.0530&0.242\\
 Eq.~\eqref{eq:softf}&240&17.24&0.0544&0.269\\
 Eq.~\eqref{eq:softf}&260&17.99&0.0559&0.297\\
 Elliott et al.& --&$17.9\pm0.4$&$0.060\pm0.010$&$0.31\pm0.07$\\\bottomrule\end{tabular}}

\fig{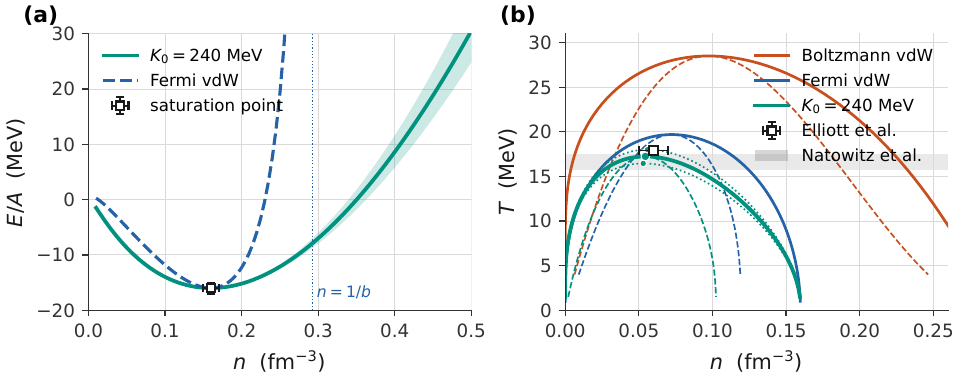}{(a) Energy per nucleon (rest mass subtracted) of symmetric matter at $T=0$: functional~\eqref{eq:softf} with $K_0=240$ MeV (solid; band: $K_0=220$--260 MeV) and the Fermi vdW model (dashed), which ends at the excluded-volume limit $n=1/b$ (dotted line). Square: conventional saturation point. (b) Coexistence (solid) and spinodal (dashed) curves for the Boltzmann and Fermi vdW models and for Eq.~\eqref{eq:softf} with $K_0=240$ MeV; dotted curves: $K_0=220$ and 260 MeV. Open square: indirect empirical critical point~\cite{elliott}; grey band: limiting-temperature estimate~\cite{natowitz}.}

The central calibration lowers $T_c$ by 2.45 MeV and $P_c$ by 0.256 MeV fm$^{-3}$ relative to the Fermi vdW reference, and the critical density moves closer to the estimate. The central $T_c$ lies slightly below the interval quoted in Ref.~\cite{elliott}, but the predictions for the adopted interval of $K_0$ overlap it, as well as part of the limiting-temperature estimate of Ref.~\cite{natowitz}. Neither estimate was used to choose $K_0$.

In the two-parameter vdW model the conditions $E/A=-16$ MeV and $P(n_0)=0$ fix both $a$ and $b$, and with them the curvature of $E/A$ at saturation; the value $K_0=762$ MeV cannot be adjusted. The third parameter $\gamma$ in Eq.~\eqref{eq:softf} makes $K_0$ independent of the saturation point. Below saturation the liquid--gas transition is governed by the same balance of attraction and repulsion, so within this family a softer functional also has a lower critical temperature and pressure. Figure~\ref{fig:kcorr}(a,b) shows this correlation: $T_c$ and $P_c$ grow almost linearly with $K_0$, by about 0.039 MeV and 0.0014 MeV fm$^{-3}$ per MeV of $K_0$. In this functional the fragment-emission estimate $T_c=17.9\pm0.4$ MeV~\cite{elliott} corresponds to $K_0\simeq247$--268 MeV, partly overlapping the giant-monopole interval $240\pm20$ MeV~\cite{garg}, and the limiting-temperature estimate~\cite{natowitz} to $K_0\simeq203$--246 MeV. The FOPI value $K_0=190\pm30$ MeV~\cite{fopi} would give $T_c=13.8$--16.5 MeV. The flow and monopole values come from different model-dependent analyses and need not coincide. The calculation determines neither the microscopic three-body force nor a unique equation of state.

Below $K_0\simeq166$ MeV the fitted exponent falls below one. The term linear in $u$ is then repulsive and the $u^\gamma$ term attractive. The limit $\gamma\to1$ requires some care. The first two saturation conditions keep $S=A+C$ and $D=(\gamma-1)C$ fixed. Hence
 \[
 Au+Cu^\gamma=Su+Du\,\frac{u^{\gamma-1}-1}{\gamma-1}
 \ \longrightarrow\ Su+Du\ln u.
 \]
The fitted $A$ and $C$ separately diverge in this limit. Setting $\gamma=1$ at finite coefficients would give only a linear term. At fixed $T>0$, the interaction pressure divided by $n^2$ diverges logarithmically in the fitted limit and as $u^{\gamma-1}$ for the fitted exponents below one. The curves in Fig.~\ref{fig:kcorr} are smooth at finite density, although a finite interaction contribution to the second virial coefficient is then absent.

\lead{Effective mass.} So far the kinetic term has been evaluated with the vacuum nucleon mass. In the simplest test the kinetic dispersion is replaced by $\sqrt{p^2+m^{*2}}-m^*$ with a constant $m^*$; the rest energy $m_Nn$ is kept, and $A,C,\gamma$ are recalibrated for each $m^*/m_N$ at the same saturation point and $K_0=240$ MeV. In realistic models, however, the effective mass depends on density. A simple Skyrme-type example is
\begin{equation}\label{eq:mstar}
 m^*(n)=\frac{m_N}{1+\alpha n/n_0},
\end{equation}
which approaches $m_N$ at low density. For each of the same values of $m^*(n_0)$, the ratio $m_N/m^*(n_0)$ fixes $\alpha$. The three saturation conditions remain unchanged. In $f_F[T,n,m^*(n)]$ the single-particle energy is $m_N+\sqrt{p^2+m^{*2}}-m^*$. Thus the rest energy is fixed. Let $\nu=(\partial f_F/\partial n)_{T,m^*}$. The total density derivative of Eq.~\eqref{eq:softf} gives
\begin{equation}\label{eq:mustar}
\begin{aligned}
 \mu_B&=\nu+\left(\frac{\partial f_F}{\partial m^*}\right)_{T,n}\frac{\dd m^*}{\dd n}+2Au+(\gamma+1)Cu^\gamma,\\
 \left(\frac{\partial f_F}{\partial m^*}\right)_{T,n}&=\frac{g}{2\pi^2(\hbar c)^3}\int_0^\infty p^2\,\bar n_p\left(\frac{m^*}{\sqrt{p^2+m^{*2}}}-1\right)\dd p,
\end{aligned}
\end{equation}
where $\bar n_p$ is the Fermi occupation number. At fixed $T$, the contribution of $f_F$ to $\chi^{-1}$ is
 \[
 \frac{\dd^2 f_F}{\dd n^2}=f_{F,nn}+2 f_{F,nm^*}m^{*\prime}
 + f_{F,m^*m^*}(m^{*\prime})^2+ f_{F,m^*}m^{*\prime\prime}.
 \]
Commas indicate partial derivatives and primes denote density derivatives. For Eq.~\eqref{eq:mstar}, $m^{*\prime}=-\alpha m_N/[n_0(1+\alpha u)^2]$ and $m^{*\prime\prime}=2\alpha^2m_N/[n_0^2(1+\alpha u)^3]$. The critical point occurs when the minimum of the total $\dd\mu_B/\dd n$ first reaches zero as $T$ decreases. The mass varies with density throughout this minimization.

\tab{mstar}{Critical parameters of symmetric matter for a constant effective mass and for the density-dependent mass~\eqref{eq:mstar}. In both cases $n_0=0.16\,\fm^{-3}$, $E/A=-16$ MeV, $P(n_0)=0$ and $K_0=240$ MeV. $A$ and $T_c$ in MeV, $n_c$ in fm$^{-3}$, $P_c$ in MeV fm$^{-3}$.}{\begin{tabular}{lrrrrrrrr}\toprule
 & \multicolumn{3}{c}{constant $m^*$} & \multicolumn{5}{c}{$m^*(n)$, Eq.~\eqref{eq:mstar}}\\\cmidrule(lr){2-4}\cmidrule(lr){5-9}
 $m^*(n_0)/m_N$ & $A$ & $T_c$ & $P_c$ & $\alpha$ & $A$ & $T_c$ & $n_c$ & $P_c$\\\midrule
 1.0 & $-104.7$ & 17.24 & 0.269 & 0 & $-104.7$ & 17.24 & 0.0544 & 0.269\\
 0.9 & $-114.3$ & 17.91 & 0.279 & 0.111 & $-105.7$ & 16.39 & 0.0536 & 0.252\\
 0.8 & $-127.4$ & 18.73 & 0.291 & 0.250 & $-106.3$ & 15.72 & 0.0536 & 0.243\\
 0.7 & $-146.2$ & 19.75 & 0.305 & 0.429 & $-104.9$ & 15.26 & 0.0546 & 0.242\\\bottomrule\end{tabular}}

Why do the two choices of $m^*$ shift $T_c$ in opposite directions (Table~\ref{tab:mstar} and Fig.~\ref{fig:kcorr})? With a constant mass, reducing $m^*/m_N$ from 1 to 0.7 raises the kinetic energy at saturation from 21.8 to 30.7 MeV per nucleon. To keep the same binding, $A$ changes from $-104.7$ to $-146.2$ MeV. The critical temperature rises from 17.24 to 19.75 MeV and $n_c$ changes by less than 2\%. With Eq.~\eqref{eq:mstar}, $A$ changes by less than 2 MeV and $T_c$ falls to 15.26 MeV.

Compare the two curvatures at the same density $n=0.05444\,\fm^{-3}$ for $m^*(n_0)=0.7m_N$. At $T=0$, both are close to $-185\,\MeV\,\fm^3$. Heating to 17.24 MeV adds $149\,\MeV\,\fm^3$ for a constant mass and $225\,\MeV\,\fm^3$ for Eq.~\eqref{eq:mstar}. The first curvature is still negative, while the second has already become positive. If the cold energy retains $m^*(n)$ and the thermal term $f_F(T,n)-f_F(0,n)$ is evaluated with $m_N$, the critical temperatures in the control calculations at mass ratios 1, 0.9 and 0.7 lie between 17.24 and 17.35 MeV.

The dilute nonrelativistic gas illustrates the sign. The change of mass in Eq.~\eqref{eq:mstar} adds $\tfrac32 nT\ln(1+\alpha u)$ to the classical free-energy density. Its contribution to the pressure is $\tfrac32\alpha T n^2/[n_0(1+\alpha u)]$. To lowest order this corresponds to an excluded volume $3\alpha/(2n_0)$ of 1.0, 2.3 or $4.0\,\fm^3$ at mass ratios 0.9, 0.8 or 0.7. For a constant mass the analogous classical term is linear in $n$ and drops out of the pressure. The calculation near the critical point uses the full Fermi integral. In degenerate normal matter the leading thermal term is quadratic in $T$.

The sign found here is specific to the chosen dispersion and its density dependence. The critical temperature alone cannot determine both $K_0$ and $m^*$. At $K_0=240$ MeV and $m^*(n_0)=0.9m_N$, the constant mass gives almost the same $T_c$ as the vacuum mass at $K_0\simeq258$ MeV. Equation~\eqref{eq:mstar} gives the value obtained with the vacuum mass at $K_0\simeq218$ MeV.

\fig{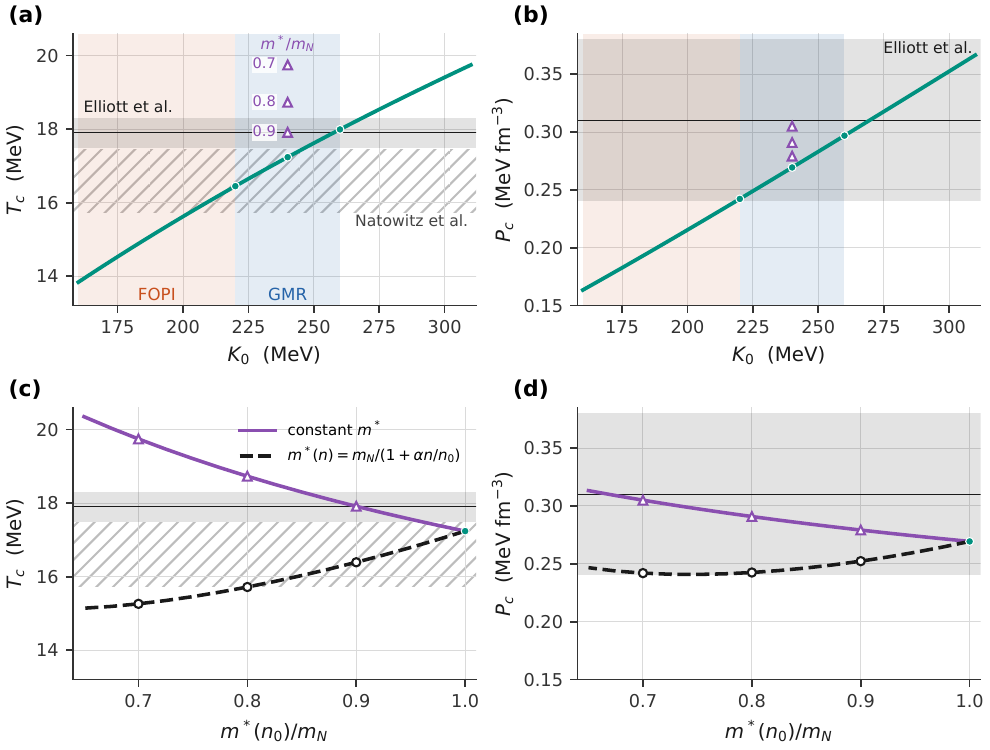}{Critical temperature and pressure of symmetric matter predicted by functional~\eqref{eq:softf}. (a,b) As functions of the incompressibility used in the calibration; dots: $K_0=220$, 240 and 260 MeV (Table~\ref{tab:softcrit}); triangles: constant kinetic effective mass $m^*/m_N=0.9$, 0.8 and 0.7 at $K_0=240$ MeV. For $K_0<166$ MeV the calibration gives $\gamma<1$. (c,d) As functions of $m^*(n_0)/m_N$ at $K_0=240$ MeV for a constant effective mass (triangles) and for the density-dependent mass~\eqref{eq:mstar} (circles; Table~\ref{tab:mstar}). Vertical bands: $K_0$ from giant monopole resonances, $240\pm20$ MeV~\cite{garg}, and from FOPI elliptic flow, $190\pm30$ MeV~\cite{fopi}. Horizontal bands in all panels: fragment-emission estimates of $T_c$ and $P_c$~\cite{elliott} (grey) and the limiting-temperature estimate of $T_c$~\cite{natowitz} (hatched).}

The critical temperatures are much lower than 97 and 147 MeV used for the fireball. In a strictly finite system there is no thermodynamic singularity of this kind: the particle-number distribution remains normalized, although it can broaden. The expansion near the critical region is given in Appendix~\ref{app:saddle}.

\subsection{Fermi liquid and pairing}

A dilute fermion gas and a degenerate Fermi liquid are different physical regimes. In a nonrelativistic gas the small parameter of the classical approximation is $n\lambda_T^3/g$; when it is not small, the quantum distribution is needed. At low temperatures almost all states below the Fermi surface are occupied. Degeneracy is characterized by the kinetic energy at the Fermi surface, not by the full chemical potential, which includes rest energy. For an isotropic spectrum with effective mass $m^*$,

\begin{equation}\label{deg}
p_F=\hbar c\left(\frac{6\pi^2n}{g}\right)^{1/3},\qquad T_F^*=\sqrt{p_F^2+m^{*2}}-m^*.
\end{equation}

To find the temperatures at which the cold approximation becomes useful, consider a reference system of free nucleons with $m_N=938.9$ MeV, spin degeneracy two for each species and fixed local proton fraction $x_p=79/197$. Equation~\eqref{PF} applies separately to neutrons and protons. Their kinetic chemical potentials follow from $n_i=\partial P_{F,i}/\partial\nu_i$. For a density variation at fixed composition, the curvature of the free-energy density is
\begin{equation}\label{eq:fixedx}
 K_x=(1-x_p)^2\chi_n^{-1}+x_p^2\chi_p^{-1},\qquad
 \chi_x=K_x^{-1},\qquad \chi_i=\left(\frac{\partial n_i}{\partial\nu_i}\right)_T.
\end{equation}
Here $\chi_i$ is calculated from the Fermi distribution $f_i(p)$ by integrating $f_i(1-f_i)/T$ with the same momentum measure as in Eq.~\eqref{PF}. At $T=0$, $\chi_i=g_i p_{F,i}\sqrt{p_{F,i}^2+m_N^2}/[2\pi^2(\hbar c)^3]$. This kinetic reference contains no nuclear forces, excluded volume, clusters or antiparticles and does not model the collision trajectory. The results are given in Table~\ref{tab:thermalref} and Fig.~\ref{fig:regimes}.
\tab{thermalref}{Kinetic Fermi temperatures $T_{F,n}$, $T_{F,p}$ and the ratio $\chi_x(T)/\chi_x(0)$ at fixed local composition $x_p=79/197$ for the temperatures (in MeV) given in the last four column headings. Free relativistic nucleons, $m_N=938.9$ MeV; all temperatures in MeV.}{\begin{tabular}{rrrrrrr}\toprule
$n_B/n_0$ & $T_{F,n}$ & $T_{F,p}$ & 10 & 20 & 40 & 70\\\midrule
1 &40.7&31.3&0.924&0.752&0.499&0.318\\
2 &63.8&49.2&0.971&0.879&0.666&0.459\\
3 &82.8&64.0&0.984&0.927&0.759&0.554\\
4 &99.5&77.0&0.989&0.950&0.816&0.623\\\bottomrule\end{tabular}}
For example, at $2n_0$ the susceptibility at 70 MeV is only 46\% of its cold value in this kinetic test, whereas at 10 MeV it is already 97\%. Figure~\ref{fig:regimes} places the HADES estimates in the same plane. For the high-temperature freeze-out solution ($T\simeq70$ MeV, $n_B\simeq1.4n_0$) the ratio is 0.38, and over the density range $n_0$--$3n_0$ of the dielectron-emitting stage it is 0.31--0.54. The temperatures reached in the dense HADES fireball therefore do not justify a zero-temperature approximation, whereas colder nuclear systems can be much closer to degeneracy. The comparison is made at the same density and composition, not at the same beam energy or along an isentrope. At low densities and temperatures fragment formation can invalidate the homogeneous free-gas reference, and interactions and composition relaxation change the response quantitatively.

\fig{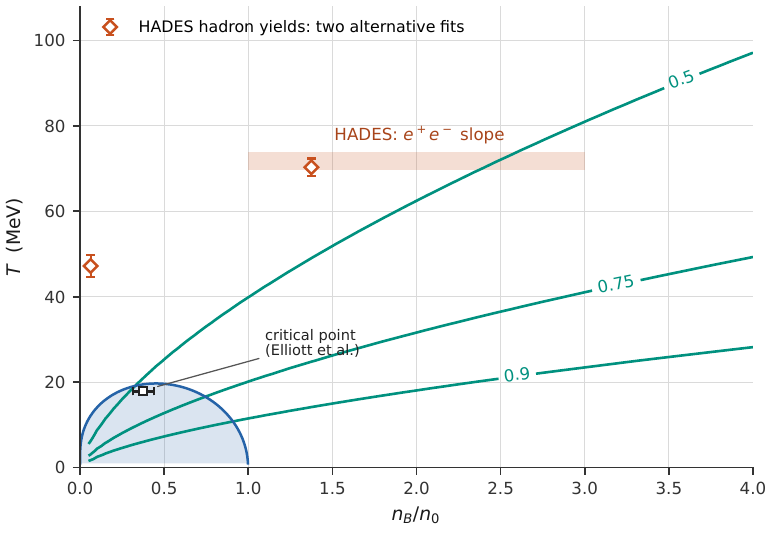}{Temperature--density plane of baryon-rich matter. Green lines: contours of $\chi_x(T)/\chi_x(0)$ for the free-nucleon reference at $x_p=79/197$ (Table~\ref{tab:thermalref}). Shaded region: liquid--gas coexistence in the Fermi van der Waals model (Fig.~\ref{fig:nuclear}); open square: critical point inferred from fragment emission~\cite{elliott}. Diamonds (not connected by an evolution curve): the two alternative solutions of the statistical fit to HADES hadron yields in Au+Au at $\sqrt{s_{NN}}=2.42$ GeV~\cite{hadesfit}; band: dielectron slope temperature $71.8\pm2.1$ MeV~\cite{hadesT}, drawn over the density range $n_0$--$3n_0$ indicated by transport calculations; the width in density is illustrative, not a measured density interval.}

Equation~\eqref{eq:softf} also provides an interacting reference at finite temperature if $f_F(T,n)$ is replaced by the sum of the proton and neutron ideal-gas free energies at fixed $x_p$. The interaction is purely isoscalar, so this extension omits the interaction part of the symmetry energy and does not describe the Au+Au trajectory. At $x_p=79/197$ the curvature is the inverse susceptibility of Eq.~\eqref{eq:fixedx} plus the interaction term of Eq.~\eqref{eq:softP}. In symmetric matter at $2n_0$ this gives $\chi(70\,\MeV)/\chi(0)=0.782$, compared with about 0.46 for the free gas at nearly the same composition. The reason is that the interaction curvature, $384\,\MeV\,\fm^3$, does not depend on temperature, whereas the kinetic curvature rises from 115 to $254\,\MeV\,\fm^3$ between $T=0$ and 70 MeV. The pressure at $2n_0$ nevertheless increases from $13.92\,\unitp$ at $T=0$ to $30.96\,\unitp$ at 70 MeV: the kinetic part grows from 7.18 to $24.22\,\unitp$, while the interaction part stays at $6.74\,\unitp$. A susceptibility ratio close to its cold value therefore does not mean that the thermal pressure is negligible. At $x_p=79/197$ the same isoscalar test gives nearly the same result (0.784), largely because the interaction has no explicit isovector term; isovector interactions, effective masses, resonances and clusters are needed for a quantitative collision calculation.

Consider again the finite reservoir of Sec.~\ref{sec:bath}. Two uniform regions of the same mean density and composition exchange baryons. Their free energies are additive and the total baryon number is fixed. What determines the width of the distribution of $N_A$? At saturation, $\dd P=n\,\dd\mu_B$ along the zero-temperature isotherm gives
\[
 \chi_0=\left(\frac{\partial n}{\partial\mu_B}\right)_{T=0,\,n_0}=\frac{9n_0}{K_0}.
\]
On the stable uniform branch, if the distribution is sufficiently broad, the Gaussian approximation gives $TVx(1-x)\chi(T,n_0)$ for the variance. Replacing the susceptibility by its cold limit gives
\begin{equation}\label{eq:softvar}
 \vv N_A\simeq \frac{9TVx(1-x)n_0}{K_0}.
\end{equation}
The cold curvatures give a ratio of about $762/240\simeq3.18$. At finite temperature the variance follows by summing the discrete weights
 \[
 w(N_A)\propto\exp\!\left[-\frac{V_A f(T,N_A/V_A)+V_D f(T,(N_f-N_A)/V_D)}{T}\right].
 \]
At $n=n_0$, $T=10$ MeV and $x=1/4$, the variances for the Fermi vdW model and Eq.~\eqref{eq:softf} are 4.18 and 13.26 for $N_f=200$. For $N_f=13\,000$ they are 269.12 and 850.68. The ratio $850.68/269.12\simeq3.16$ includes the change in curvature with temperature. The Gaussian approximation with the finite-temperature susceptibility gives 269.08 and 850.51 for the larger system. For the smaller one the sums exceed the Gaussian values by about 1\%.

These sums use the bulk free energies of uniform matter with one fluctuating baryon number. The large value of $N_f$ tests the dependence on size. It is unrelated to the baryon content of a single collision. Surface interactions, clusters and finite-wavelength quantum correlations are omitted. Near the spinodal or the critical point the quadratic approximation fails. A finite sum alone cannot establish homogeneous equilibrium in the coexistence region.

If $T\ll T_F^*$, small excitations of the interacting system can be described by Landau quasiparticles~\cite{shabal,alp}. The effective mass characterizes the slope of their spectrum near the Fermi surface. Denote the density of states per unit volume by $\mathcal N_F(0)$ (not the particle number at the saddle). For an isotropic spectrum, $\mathcal N_F(0)=gp_F^2/[2\pi^2(\hbar c)^3v_F]$, where $v_F$ is the derivative of the quasiparticle energy with respect to momentum at $p=p_F$.

A small uniform density change $\delta n$ shifts the Fermi surface; the kinetic contribution to the change of the chemical potential is $\delta n/\mathcal N_F(0)$. Quasiparticle interactions add $f_0^s\delta n$, where $f_0^s$ is the spin-symmetric angular average of the interaction. Introduce the dimensionless Landau parameter $F_0^s=\mathcal N_F(0)f_0^s$. Then, to leading order at low temperature,

\begin{equation}\label{landau}
\left(\frac{\partial\mu}{\partial n}\right)_T\simeq\frac{1+F_0^s}{\mathcal N_F(0)},\qquad\kappa_T^{-1}=n^2\left(\frac{\partial\mu}{\partial n}\right)_T.
\end{equation}

Here $\kappa_T$ is the isothermal compressibility. The second equality follows from $\dd P=n\dd\mu$ at constant temperature. A larger positive $F_0^s$ means that a larger chemical-potential change is required to change the density. As $F_0^s\to-1$, the uniform normal branch approaches mechanical instability. The parameters $F_0^s$ and $m^*$ must be determined from the same functional as the equation of state, or introduced as justified residual corrections. Adding a full Landau contribution to an already interacting van der Waals equation would double count part of the interaction.

The connection with the saddle point method is now evident. At fixed temperature and volume, $\partial\mu/\partial N=(1/V)\partial\mu/\partial n$. Substituting this in Eq.~\eqref{bathcurv} for two uniform regions of the same composition, with conserved total particle number and no inter-region interaction, yields

\begin{equation}\label{flvar}
\vv N_A\simeq TVx(1-x)\left(\frac{\partial n}{\partial\mu}\right)_T\simeq\frac{TVx(1-x)\mathcal N_F(0)}{1+F_0^s}.
\end{equation}

This formula for thermal fluctuations has the same structure as Eq.~\eqref{bathhom}; only the susceptibility is different. At low temperature it does not give the full quantum variance of the particle number in a spatial region, which requires correlation functions at finite momentum. Nor should it be applied to a hot nondegenerate gas.

At low temperature, attraction between fermions near the Fermi surface can lead to pairing. In the simplest isotropic BCS model~\cite{bcs}, the excitation energy is $E_p=\sqrt{\xi_p^2+\Delta^2}$, where $\xi_p$ is the normal quasiparticle energy relative to the effective chemical potential and $\Delta$ the energy gap. In the weak-coupling limit the gap vanishes at $T_c\simeq0.567\Delta(0)$. Typical critical temperatures for nucleon pairing are of the order of 1 MeV and do not exceed a few MeV, far below 97--147 MeV. The following formulas therefore refer to cold degenerate nuclear matter and not to superfluidity of the hot fireball.

To examine the effect of pairing on pressure and fluctuations, let the free-energy density $f(T,n,\Delta)=F/V$ depend on particle density and the gap. The equilibrium gap $\Delta(n,T)$ minimizes the free energy, so that $(\partial f/\partial\Delta)_{T,n}=0$. For the equilibrium free energy $f_{\rm eq}(T,n)=f[T,n,\Delta(n,T)]$, its first density derivative is $\mu=\partial f/\partial n$, since the term with $\partial f/\partial\Delta$ vanishes. A second derivative, however, must include the change of gap. Differentiating the minimum condition with respect to $n$ gives

\[0=\frac{\partial^2 f}{\partial n\partial\Delta}+\frac{\partial^2 f}{\partial\Delta^2}\frac{\dd\Delta}{\dd n},\qquad\frac{\dd\Delta}{\dd n}=-\frac{\partial^2 f/\partial n\partial\Delta}{\partial^2 f/\partial\Delta^2}.\]

Substitution of this derivative into $\dd\mu/\dd n$ yields

\begin{equation}\label{paircurv}
\frac{\dd^2 f_{\rm eq}}{\dd n^2}=\frac{\partial^2 f}{\partial n^2}-\frac{(\partial^2 f/\partial n\partial\Delta)^2}{\partial^2 f/\partial\Delta^2}.
\end{equation}

For a stable gap the denominator is positive, so the adjustment of the gap reduces the curvature compared with a calculation at fixed gap and can enhance the thermal fluctuations~\eqref{flvar}. Whether the compressibility increases or decreases relative to the normal phase depends also on the first term. If $\delta f_{\rm pair}$ is the difference between the equilibrium free-energy densities of the paired and normal phases, then at the same $T,n$

\begin{equation}\label{pairP}
\delta\mu_{\rm pair}=\frac{\dd\delta f_{\rm pair}}{\dd n},\qquad\delta P_{\rm pair}=n\frac{\dd\delta f_{\rm pair}}{\dd n}-\delta f_{\rm pair}.
\end{equation}

Thus, although the condensation energy is negative, the sign of the pressure correction cannot be determined without the density dependence of the gap and of the density of states. Numerical predictions require a consistent determination of $m^*, F_0^s,\Delta$ and the normal free energy. How does the curvature change if the composition also adjusts to a density fluctuation?

\subsection{Multicomponent correlations and the response of dense matter}\label{sec:dense_response}

The relation~\eqref{flvar} can be extended to a mixture whose composition changes during compression. Let $n_B$ be the baryon density and let $\mathbf y$ denote independent internal composition variables and, where applicable, gap amplitudes. Charge neutrality and any other imposed constraints are incorporated in the choice of these variables. On a stable equilibrium branch $f_{\mathbf y}=0$. Differentiating this condition, as in Eq.~\eqref{paircurv}, gives
\begin{equation}\label{eq:relaxed_curv}
 K_B=\frac{\dd^2 f_{\rm eq}}{\dd n_B^2}
 =f_{n_B n_B}-f_{n_B\mathbf y}f_{\mathbf y\mathbf y}^{-1}f_{\mathbf y n_B},
 \qquad \chi_B=K_B^{-1}.
\end{equation}
The derivatives are taken at fixed temperature. The inverse is restricted to independent stable directions. Provided the corresponding Hessian is positive definite, a change in composition reduces the curvature relative to its value at fixed internal variables. In the normal mixture the same curvature is built from $K_{ij}=\partial\mu_i/\partial n_j$; in the dilute classical approximation this reduces to $TH_{ij}$ with $H_{ij}$ from Eq.~\eqref{H}. It is therefore essential to retain the mixed derivatives rather than only the most abundant species.

Cold neutron--proton matter provides an illustration. Let $E_3$ be the three-nucleon contribution to energy per baryon and $x_p=n_p/n_B$ the proton fraction. At fixed $x_p$, $P_3=n_B^2\partial E_3/\partial n_B$. Its weighted mean can be obtained from two energies, without numerical differentiation of a sparse table:
\begin{equation}\label{eq:mean3}
 \overline P_3(a,b)=\frac{\displaystyle\int_a^b P_3(n_B)\,\dd n_B/n_B^2}{1/a-1/b}
 =\frac{E_3(b)-E_3(a)}{1/a-1/b}.
\end{equation}
In separate calculations of cold matter~\cite{nscomp}, the first-order Hartree--Fock contribution was resolved into $nnn$, $nnp$, $npp$ and $ppp$ triplets for seven sets of nuclear interactions. Between $n_0=0.16\,\fm^{-3}$ and $2n_0$, at $x_p=0.05$, the mixed triplets account for 23.0--28.8\% of $\overline P_3$, not of the total pressure. At $n_0$ their contribution to the mixed derivative $K_{np}^{(3)}=\partial^2\varepsilon_3/(\partial n_n\partial n_p)$ is 336--501 MeV\,$\fm^3$. The superscript denotes only the three-nucleon term; its value is not the full $K_{np}$. In a sensitivity test which preserves the energies of pure neutron and symmetric matter, the equilibrium derivative $\dd\mu_B/\dd n_B$ increases from about 223 to 230--232 MeV\,$\fm^3$ at $n_0$. The corresponding equilibrium susceptibility decreases by about 3--4\%, despite the much larger mixed share of the three-nucleon pressure. The full interaction must not be added to the fitted energy a second time. These results show why contributions to the pressure and to the fluctuation response must be distinguished.

These calculations identify the thermodynamic quantity to be compared between different collision energies: the isothermal curvature at the appropriate conserved charges. They also show why a cold neutron-star table cannot be used directly in a fireball calculation at 50--100 MeV. For normal, sufficiently degenerate matter with smooth quasiparticle spectra, the leading thermal correction to the free-energy density is $-\pi^2 T^2\sum_i\mathcal N_{F,i}(0)/6$ at fixed component densities. Its second density derivatives modify the susceptibility. At temperatures comparable to the Fermi temperature the full finite-temperature functional is required. Pairing changes the low-temperature expansion when $T$ is below the pairing critical temperature. In what follows the cold equations of state serve as reference limits, not as collision-temperature equations of state.

The comparison at higher densities uses four cold, neutral equilibrium equations of state from Ref.~\cite{nscomp}: the nucleon reference U3, a continuation H specified by its compressional response without assigning a composition, and the two smooth continuations T and K towards the quark branch of QHC21~\cite{qhcbridge}. In these models the interpolation does not determine the microscopic composition. At zero temperature, $\dd\varepsilon=\mu_B\dd n_B$ and $\dd P=n_B\dd\mu_B$. For $s=\dd P/\dd\varepsilon=c_s^2/c^2$ one obtains
\begin{equation}\label{eq:chi_sound}
 \chi_B=\frac{\dd n_B}{\dd\mu_B}=\frac{n_B}{\mu_B s}.
\end{equation}
The leading thermal contribution at low nonzero temperature can be estimated for two additive, locally neutral, equilibrated regions with fixed total baryon number. Expansion of their free energies gives
\begin{equation}\label{eq:chi_reservoir}
 \frac{\vv N_{B,A}}{T}\simeq
 \left(\frac{1}{V_A\chi_{B,A}}+\frac{1}{V_D\chi_{B,D}}\right)^{-1}.
\end{equation}
For identical equilibrium densities and susceptibilities in the two regions this reduces to $Vx(1-x)\chi_B$, where $x=V_A/V$. Hence the ratio of cold susceptibilities at the same density measures the ratio of the leading thermal variances at the same geometry and sufficiently low temperature. The formula assumes that the relevant reactions equilibrate on the timescale considered and that the volumes are large enough for the Gaussian approximation to the discrete particle-number sum. The cold susceptibilities approximate their low-temperature values; boundary interactions, gravity and quantum number fluctuations at zero temperature are excluded.

\fig{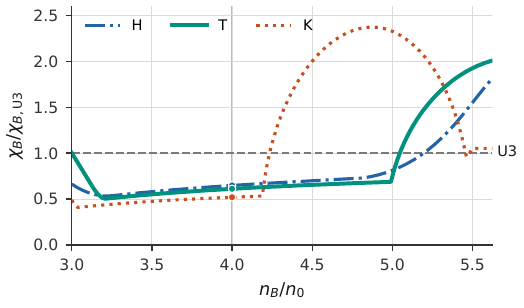}{Equilibrium baryon susceptibility relative to U3 (dashed line) at the same baryon density, calculated from Eq.~\eqref{eq:chi_sound} with the tabulated cold equations of state of Ref.~\cite{nscomp}. Dots mark the values at $4n_0$; the steep change near $5n_0$ is resolved by the energy interpolant.}

At $4n_0$ the ratios $\chi_B/\chi_{B,\mathrm{U3}}$ for H, T and K are 0.648, 0.611 and 0.520. In model T the pressure exceeds that in U3 by about $69\,\unitp$, while the leading thermal variance at the same geometry is smaller by 39\%. At $5n_0$ the ratios for H and K are 0.812 and 2.327. The rise for K reflects a softer response after rapid pressure growth. For T the squared sound speed leaves its plateau $s=0.85$ just below $5n_0$. The ratio then rises from 0.687 at $4.99n_0$ to 1.016 at $5.05n_0$. Figure~\ref{fig:response} shows this variation using derivatives of a single energy-density interpolant for each model. Even H and T, which support nearly the same maximum stellar mass, have different local responses. The 39\% reduction applies specifically to T at $4n_0$ and cannot be inferred from the presence of quarks alone.

These results complement the finite-reservoir calculation by showing how its thermodynamic curvature depends on the underlying model of dense matter. They refer to the cold equilibrium limit and cannot serve as estimates of baryon or electric-charge fluctuations at the temperatures of the hadronic fireball.

\section{Multicomponent van der Waals gas}\label{sec:multi}

\subsection{Equation of state and fluctuations}

The results of Section~\ref{sec:two} extend to an arbitrary number of particle species. Let $i=1,\ldots,K$, and $n_i=N_i/V$. In a dilute classical gas with symmetric coefficients $B_{ij}$ the total free energy is

\begin{equation}\label{Fmulti}
F=VT\left\{\sum_i n_i\left[\ln\frac{n_i}{g_i\varphi(m_i,T)}-1\right]+\sum_{ij}B_{ij}n_i n_j\right\}.
\end{equation}

In the double sum the diagonal terms enter once and the mixed terms twice, as in Eq.~\eqref{twobulk}. Differentiation gives

\begin{equation}\label{multibulk}
\begin{aligned}P/T&=\sum_i n_i+\sum_{ij}B_{ij}n_i n_j,\\\mu_i/T&=\ln\frac{n_i}{g_i\varphi(m_i,T)}+2\sum_jB_{ij}n_j,\\n_i&=g_i\varphi(m_i,T)\exp\left[\frac{\mu_i}{T}-2\sum_jB_{ij}n_j\right].\end{aligned}
\end{equation}

These equations generalize Eqs.~\eqref{Pev}, \eqref{muvir} and~\eqref{density} to a mixture. The third line is solved self-consistently; for a prescribed composition the chemical potentials follow from the second line. For a finite system the pair terms in the canonical partition function must contain $N_i(N_j-\delta_{ij})$, where $\delta_{ij}=1$ for $i=j$ and zero otherwise. Replacing $B_{ij}$ by $B_{ij,R}$ and differentiating with respect to volume yields the finite analogue of Eq.~\eqref{PR}.

Fluctuations require the change of each chemical potential with the density of every species. Define the matrix of second derivatives $H_{ij}$ from the same functional $f=F/V$:

\begin{equation}\label{H}
H_{ij}=\frac1T\left(\frac{\partial\mu_i}{\partial n_j}\right)_T=\frac1T\frac{\partial^2 f}{\partial n_i\partial n_j}=\frac{\delta_{ij}}{n_i}+2B_{ij}.
\end{equation}

The last equality applies to Eq.~\eqref{Fmulti}. The symmetry $H_{ij}=H_{ji}$ follows from the existence of a common free energy. Write deviations from the saddle as $\Delta N_i=N_i-N_i^*$. The quadratic term in the expansion of $\Phi$ is $-\sum_{ij}H_{ij}\Delta N_i\Delta N_j/(2V)$. If this form is negative in every allowed direction, multidimensional Gaussian integration gives

\begin{equation}\label{cov}
\langle\Delta N_i\Delta N_j\rangle\simeq V(H^{-1})_{ij},\qquad\frac{\partial n_i}{\partial\mu_j}=\frac{(H^{-1})_{ij}}{T}.
\end{equation}

Here no exact global constraints on $N_i$ are assumed. For example, for two species the inverse is $\begin{pmatrix}H_{22}&-H_{12}\\-H_{12}&H_{11}\end{pmatrix}/(H_{11}H_{22}-H_{12}^2)$. Interactions between species therefore modify both the individual variances and their correlation. For a Fermi liquid or paired matter the appropriate free-energy derivatives in Section~\ref{sec:baryon} replace the right-hand side of Eq.~\eqref{H}. Positive definiteness must be checked in all allowed directions, not only for changes of total density at fixed composition. Linearizing $P(n_1,\ldots,n_K)$ gives $\operatorname{Var}P\simeq (\nabla_nP)^t H^{-1}(\nabla_nP)/V$ in this ensemble. This variance arises from fluctuating particle numbers and is not the full microscopic variance of the stress tensor.

\subsection{Conservation of charges and energy}

As in the pion example, hadron numbers can change. Strong reactions, however, conserve total baryon number $\mathcal B_f$, electric charge $Q_f$ and strangeness $S_f$. Denote them by the vector $\mathbf C_f=(\mathcal B_f,Q_f,S_f)^t$. A particle of species $i$ carries the quantum numbers $\mathbf q_i=(\mathcal B_i,Q_i,S_i)^t$. Only sets of $N_i$ for which $\sum_i\mathbf q_iN_i=\mathbf C_f$ should therefore remain in the partition function. This can be written using a Kronecker delta:

\begin{equation}\label{proj}
Z_X(T,V_X,\mathbf C_X)=\sum_{N_1,\ldots,N_K\geq0}Z_X(T,V_X,N_1,\ldots,N_K)\,\delta_{\sum_i\mathbf q_i N_i,\mathbf C_X}.
\end{equation}

The index $X$ denotes the whole system or one region. If regions $A$ and $D$ are additive, Eq.~\eqref{Zf} becomes

\begin{equation}\label{chargeZ}
Z_f(T,V,\mathbf C_f)=\sum_{\mathbf C_A}Z_A(T,V_A,\mathbf C_A)Z_D(T,V_D,\mathbf C_f-\mathbf C_A).
\end{equation}

In chemical equilibrium, the potentials of individual species in the conjugate open ensemble are expressed through the conserved-charge potentials: $\mu_i=\mathcal B_i\mu_B+Q_i\mu_Q+S_i\mu_S$. For a neutral pion in full chemical equilibrium $\mu_i=0$. Nonconservation of pion number is therefore compatible with exact charge conservation. At large particle numbers the multidimensional saddle point method may be used, but for a rare species the sum is better left discrete. Appendix~\ref{app:saddle} gives an example of such a combined calculation and the correction formulas.

In the Gaussian approximation the constraints can be imposed explicitly. Denote the covariance matrix of particle numbers before imposing conservation laws by $\Sigma$, and the matrix mapping changes in these numbers to changes in total charges by $L_c$. Exact conservation requires $L_c\Delta\mathbf N=0$. Removing the part of the Gaussian fluctuations that would change total charges gives the familiar conditional Gaussian covariance

\begin{equation}\label{constraint}
\Sigma_c=\Sigma-\Sigma L_c^t(L_c\Sigma L_c^t)^{-1}L_c\Sigma.
\end{equation}

This formula assumes independent constraints with a nonsingular covariance matrix. Left multiplication by $L_c$ gives zero, as required for exactly conserved charges. If interactions across the internal surface are present, $\Sigma$ must include correlations between regions $A$ and $D$.

So far the temperature has been prescribed. For an isolated fireball it is natural to conserve the energy $E_f$ exactly as well. For additive subsystems the product of canonical partition functions is then replaced by a sum over charges and an integral over energy of the product of densities of states $\Omega_A(E_A,\mathbf C_A)\Omega_D(E_f-E_A,\mathbf C_f-\mathbf C_A)$~\cite{hauer,begun}. At fixed conserved charges, expansion of the reservoir entropy in energy contains, besides the linear term $-\Delta E_A/T$, the quadratic term $-(\Delta E_A)^2/(2T^2C_{V,D})$, where $C_{V,D}$ is its heat capacity. A finite energy reservoir therefore affects even the numbers of neutral particles.

For an ideal neutral Boltzmann gas, the conditional Gaussian variance at fixed total energy gives $\operatorname{Var}(N_A\mid E_f)/\langle N_A\rangle\simeq1-x\langle E\rangle^2/\langle E^2\rangle$, where $E$ is the energy of one particle. For massless particles $\langle E\rangle=3T$, $\langle E^2\rangle=12T^2$, so the scaled variance at $x=1/4$ is 0.8125. Direct microcanonical counting for a massless gas with $g=1$ at $T=147$ MeV, $V=600\,\fm^3$ and total energy equal to its grand canonical mean gives 0.81218. Momentum was not fixed in this example. For an actual collision, total momentum and collective motion must also be included.

\subsection{Interactions across the internal dividing surface}\label{sec:cross}

The initial division of the fireball into $A$ and $D$ assumed additive free energies. Two particles can, however, interact across the dividing surface. The dashed circle in Fig.~\ref{fig:pairs} merely bounds the region in which the particles are counted. Particles can cross the surface freely.

\fig{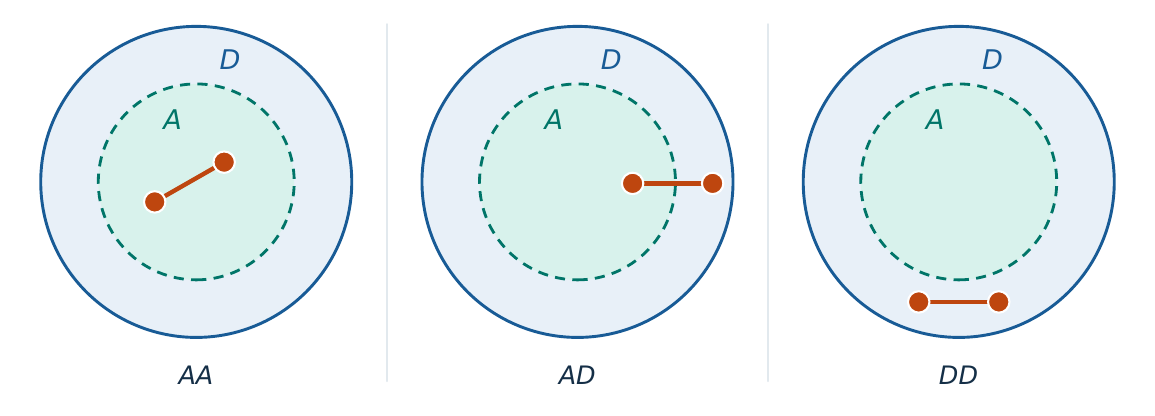}{Pairs in a central section of the same spherical volume, with $V_A/V=1/4$. Both particles lie in $A$ for $AA$ and in the surrounding shell $D$ for $DD$. For $AD$ the line joining the particles crosses the dashed dividing surface. This surface places no restriction on the interaction.}

For each of the three pair types (Fig.~\ref{fig:pairs}), determine the mean pair function $1-\exp[-U_{ij}(r)/T]$ over the available volumes. Introduce dimensionless quantities

\begin{equation}\label{K}
K_{XY}^{ij}=\frac{1}{2V_XV_Y}\int_X\dd^3r_1\int_Y\dd^3r_2\,[1-\e^{-U_{ij}(|\mathbf r_1-\mathbf r_2|)/T}],\quad X,Y=A,D.
\end{equation}

Let $A$ be a sphere of radius $R_A=x^{1/3}R$ concentric with the sphere of radius $R$ accessible to the particle centres. The species indices are omitted here. If the shell thickness $R-R_A$ is at least $L$, a sphere of interaction range $L$ about any centre in $A$ lies entirely inside the fireball. Hence $V_A K_{AA}+V_D K_{AD}=B$. Since $V_A K_{AA}=B_{R_A}$, where $B_{R_A}$ is given by Eq.~\eqref{BR} with $R$ replaced by $R_A$, it follows that $K_{AD}=(B-B_{R_A})/V_D$. Dividing the full double integral into four parts gives

\[V_A^2K_{AA}+2V_AV_DK_{AD}+V_D^2K_{DD}=VB_R.\]

Substituting $V_A=xV$ and $V_D=(1-x)V$ gives all three integrals:

\begin{equation}\label{lens}
\begin{aligned}K_{AA}&=\frac{B_{R_A}}{xV},\qquad K_{AD}=\frac{B-B_{R_A}}{(1-x)V},\\K_{DD}&=\frac{B_R-2xB+xB_{R_A}}{(1-x)^2V}.\end{aligned}
\end{equation}

Thus the inter-region integral can be nonzero even when the bulk $B=0$. For the test well in Fig.~\ref{fig:well} at $T=147$ MeV it is negative, since shorter-range repulsion and longer-range attraction cross the dividing surface differently. If this integral is dropped while $K_{AA}$ and $K_{DD}$ are kept, the full pair integral depends on the arbitrary position of the internal boundary.

\subsection{Electric charge fluctuations}

Consider a neutral fireball, $Q_f=0$. Let $Q_A$ be the electric charge of region $A$. First consider the noninteracting limit. Each particle lies in region $A$ with probability $x$, independently of the others. If particle $\alpha$ has charge $q_\alpha$ in units of the proton charge, its contribution to the region's charge variance is $q_\alpha^2 x(1-x)$. For pions $q_\alpha=0,\pm1$, so $M=\sum_\alpha q_\alpha^2$ is the total number of charged pions. Exact neutrality makes the mean charge of the region zero even when multiplicity varies. Averaging over the charged-pion number gives

\begin{equation}\label{binom}
\vv Q_A=x(1-x)\langle M\rangle.
\end{equation}

With interactions the positions of two particles are no longer independent. To isolate this effect, subtract the contribution of independent placement from the variance. In the interacting gas the fraction of charged particles in the inner region can differ from $x$. Denote it by $p=\langle M_A\rangle/\langle M\rangle$, where $M_A$ is the sum of squared charges in the inner region. Define

\begin{equation}\label{X}
X_Q=\frac{V}{2x(1-x)}\left[\frac{\vv Q_A}{\langle M\rangle}-p(1-p)\right].
\end{equation}

The prefactor gives $X_Q$ the dimension of a virial coefficient (fm$^3$). In the ideal gas $p=x$ and $X_Q=0$, so $X_Q$ measures the small departure from independent placement rather than the full variance. This must be kept in mind when interpreting the numerical results below.

To isolate first order, replace the pair weight $1-w_{ij}(r)$ by $1-\epsilon w_{ij}(r)$, where $w_{ij}(r)=1-\exp[-U_{ij}(r)/T]$. The ideal gas corresponds to $\epsilon=0$ and the original pair weight to $\epsilon=1$. Define

\begin{equation}\label{Kcomb}
\mathcal K_{ij}=Vx(1-x)(K_{AA}^{ij}-2K_{AD}^{ij}+K_{DD}^{ij}).
\end{equation}

Appendix~\ref{app:charge} shows how this expression arises when averaging the product of charges of two particles. For a neutral system with identical pair functions for all species, $\mathcal K_{ij}=\mathcal K$. The first correction to $X_Q$ is then particularly simple:

\begin{equation}\label{main}
\left.\frac{\partial X_Q}{\partial\epsilon}\right|_{0^+}=\mathcal K=B+\frac{(B_{R_A}-B)+x(B_R-B)}{1-x}.
\end{equation}

This is a linear-response result and not an exact formula for an arbitrarily strongly interacting gas. It shows that at $B=0$ the charge fluctuations still receive geometric contributions. At fixed volume fraction $x$, $\mathcal K$ in this case decreases as $1/R$.

What fraction of this correction is lost if interactions across the internal surface are neglected? At $B=0$, Eq.~\eqref{main} gives $\mathcal K=(B_{R_A}+xB_R)/(1-x)$. The term disappearing when $K_{AD}=0$ is $-2Vx(1-x)K_{AD}=2xB_{R_A}$. At large $R$ and fixed $x$ the leading terms in $B_{R_A}$ and $B_R$ are proportional to $1/R_A$ and $1/R$, respectively. Hence $B_{R_A}/B_R\to x^{-1/3}$ if the leading surface coefficient is nonzero. Dividing the omitted term by the complete result gives

\begin{equation}\label{loss}
\frac{\mathcal K-\mathcal K|_{K_{AD}=0}}{\mathcal K}\longrightarrow\frac{2x(1-x)}{1+x^{4/3}}.
\end{equation}

At $x=1/4$ the right-hand side is about 0.324: neglecting inter-region pairs reduces the linear interaction residual by about one third. Both residuals tend to zero as the fireball grows, so the value of 32.4\% does not mean a one-third change of the full variance.

\fig{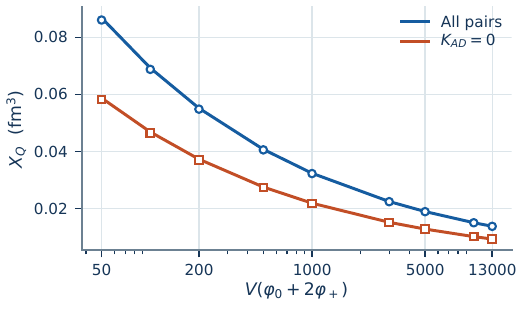}{$X_Q$ for a neutral pion gas at $T=147$ MeV and $x=1/4$ with the test potential of Fig.~\ref{fig:well}. Lines: linear response; points: direct sums in the exponentiated pair model. Horizontal axis: open ideal-gas multiplicity.}

To estimate the size of the effect, exponentiate the first pair term in the statistical weight. This model retains the correct first derivative with respect to $\epsilon$ but is not an exact solution of the full interacting-particle problem at $\epsilon=1$. For identical potentials of all species, direct summation over the total multiplicity and the number of particles in the inner region is possible, as explained in Appendix~\ref{app:charge}. Results are given in Table~\ref{tab:charge}.

\tab{charge}{Test pion gas, $T=147$ MeV, $V=600$ fm$^3$, $x=1/4$, $Q_f=0$. $P$ in MeV/fm$^3$, $X_Q$ in fm$^3$.}{\begin{tabular}{lrrrr}\toprule & $\langle N_f\rangle$ & $P$ & $\vv Q_A$ & $X_Q$\\\midrule Ideal gas &62.12&15.220&7.7048&0\\ All pairs &61.70&15.184&7.6882&0.08006\\ Without $AD$ pairs &61.37&15.156&7.6194&0.05411\\\bottomrule\end{tabular}}

The table shows that $X_Q$ differs by 32.4\%, but the full variance decreases by only 0.90\% and the mechanical pressure by 0.19\%. At an ideal-gas multiplicity scale of 13000 (volume 124553 fm$^3$), the full sum gives $\langle N_f\rangle=12984.25$, $\operatorname{Var}Q_A=1618.28$, and $X_Q=0.01377\,\fm^3$. Removing inter-region pairs reduces the residual by 32.41\%, the full variance by 0.155\%, and pressure by 0.0311\%. In Fig.~\ref{fig:charge} both curves decrease, while their relative difference persists, as predicted by Eq.~\eqref{loss}. The essential result is thus the geometric dependence of the small departure from the binomial distribution, not a large effect on the total pressure.

Real pions have different charge interaction channels. Changing only the well depth $u_{+-}$ for oppositely charged pions can even change the sign of the residual $X_Q$. This does not imply negative variance: the residual is a difference of two positive quantities. Such a test calculation is given in Appendix~\ref{app:charge}. Comparison with measured charge and baryon-number fluctuations~\cite{netq,netp} requires realistic pair functions, resonance decays and a relation between the spatial volume and the momentum acceptance in which particles are detected.

\subsection{Pressure with variable particle number}

Consider one more difference between a hot fireball and a gas with fixed particle number. At fixed density a positive $C_R$ in Eq.~\eqref{PR} increases the pressure. If the particle number can change, however, repulsion also lowers the equilibrium density and hence the ideal-gas part of the pressure. The sign of the net correction therefore requires a separate calculation.

For identical pair functions, the first-order change of the total statistical weight relative to the ideal weight is $-\epsilon B_R N_f(N_f-1)/V$. Differentiating the normalized mean $\langle N_f\rangle$ gives

\begin{equation}\label{nresp}
\left.\frac{\partial\bar n}{\partial\epsilon}\right|_0=-\frac{B_R}{V^2}\operatorname{Cov}_0[N_f,N_f(N_f-1)].
\end{equation}

The subscript 0 denotes averaging in the ideal gas subject to the appropriate conservation laws. The direct pair term in pressure is $TC_R\langle N_f(N_f-1)\rangle_0/V^2$ at this order. Adding the density-change contribution yields

\begin{equation}\label{sign}
\left.\frac{\partial(P/T)}{\partial\epsilon}\right|_0=\frac{C_R\langle N_f(N_f-1)\rangle_0-B_R\operatorname{Cov}_0[N_f,N_f(N_f-1)]}{V^2}.
\end{equation}

At fixed particle number the covariance vanishes. For variable nonnegative integer multiplicity the covariance with the nondecreasing function $N_f(N_f-1)$ is nonnegative. For the pions in Table~\ref{tab:charge}, the direct term increases pressure by 0.0695 MeV/fm$^3$, whereas the density reduction contributes $-0.1054$ MeV/fm$^3$. The total correction, $-0.036$ MeV/fm$^3$, is therefore negative, although the correction at fixed density is positive; it agrees with the pressure difference in Table~\ref{tab:charge}. When different equations of state are compared, the thermodynamic conditions of the comparison must therefore be specified.

\section{Summary and conclusions}

The present work extends the van der Waals model of a finite nuclear fireball~\cite{old} within the multicomponent gas formalism of Ref.~\cite{gkk}. The leading virial expressions for pressure, chemical potential and density remain unchanged. Finite-volume corrections require counting $N(N-1)/2$ distinct pairs and retaining the full chemical-potential derivative in the saddle point method. In the open homogeneous pair model this leads to cancellation of the volume-independent term in the logarithm of the partition function that is linear in $B$. The next order is considered in Appendix~\ref{app:saddle}.

For a finite reservoir the change of free energy is given by an integral of the chemical potential. In the test case with a fixed subsystem fraction, replacing this integral by a product changes the density by about 18\%, the pressure by 16\% and the variance by 33\%, even at large multiplicity. If only the reservoir is enlarged, the difference vanishes in the limit of an infinite reservoir for a stable model.

Geometry modifies the pair integral even at zero bulk coefficient $B(T)$. For a spherical fireball with a sharp boundary and identical pair functions, Eq.~\eqref{loss} gives the fraction of the linear charge-fluctuation response lost when inter-region pairs are omitted. At $x=1/4$ it is about 32.4\% of the small residual. The change in the total variance is much smaller. Quantitative application to actual collisions requires control of quantum and many-particle correlations as well as realistic emission geometry.

The HADES measurements and the fragmentation of nuclei at lower beam energies illustrate the range of temperatures involved. At twice saturation density the free-nucleon reference gives $\chi_x(T)/\chi_x(0)\simeq0.46$ at 70 MeV and 0.97 at 10 MeV. The response at the higher-temperature HADES freeze-out solution is only about 0.38 of its cold value in this reference gas.

Bose statistics and exact charge conservation affect the pion density in opposite directions. For symmetric nuclear matter the Fermi van der Waals model gives $K_0\simeq762$ MeV. Fixing the density-dependent functional instead by the saturation density, binding energy and $K_0=240$ MeV gives $T_c=17.24$ MeV, $n_c=0.05444\,\fm^{-3}$ and $P_c=0.26936\,\unitp$ without fitting the critical point. The discrete particle-number variance at 10 MeV increases by a factor of 3.16. The change of $T_c$ with effective mass depends on the density derivative of the spectrum. Within the two parametrizations considered, reducing $m^*(n_0)$ raises $T_c$ for a constant mass and lowers it for Eq.~\eqref{eq:mstar}. A value of $T_c$ alone cannot fix both the mass and the incompressibility.

For a degenerate Fermi liquid, relaxation of the composition and the pairing gap enters the same free-energy curvature. At $4n_0$ model T gives a 39\% smaller leading thermal variance than U3. This suppression need not persist at higher density. The hot fireball requires its own finite-temperature response. The nuclear liquid--gas critical point studied here is distinct from chemical freeze-out inferred from particle yields~\cite{andronic} and from the chiral crossover in QCD~\cite{hot}. The present model does not locate a QCD critical point.

\FloatBarrier\appendix

\section{Corrections to the saddle point approximation}\label{app:saddle}

This appendix gives the details needed to verify the higher-order corrections; in Section~\ref{sec:one} the quadratic expansion was sufficient. Let $N_{\max}$ be the maximum of the full logarithmic statistical weight, including factorials. Write $\delta N=N-N_{\max}$ and $\sigma_N^2=-1/\Phi''(N_{\max})$. All derivatives below are evaluated at this point. The expansion is

\begin{align*}\Phi(N)&=\Phi(N_{\max})-\frac{(\delta N)^2}{2\sigma_N^2}+\frac{\Phi'''(\delta N)^3}{6}+\frac{\Phi^{(4)}(\delta N)^4}{24}+\cdots,\\\e^{\Phi(N)}&\simeq\e^{\Phi(N_{\max})-(\delta N)^2/(2\sigma_N^2)}\left[1+\frac{\Phi'''(\delta N)^3}{6}+\frac{\Phi^{(4)}(\delta N)^4}{24}+\frac{(\Phi''')^2(\delta N)^6}{72}\right].\end{align*}

In the Gaussian integral odd moments vanish, whereas $\langle(\delta N)^4\rangle_G=3\sigma_N^4$ and $\langle(\delta N)^6\rangle_G=15\sigma_N^6$. The next correction to the logarithm of the partition function after Eq.~\eqref{gauss0} is therefore

\begin{equation}\label{nextfull}
\delta\ln Z=\frac{\Phi^{(4)}\sigma_N^4}{8}+\frac{5(\Phi''')^2\sigma_N^6}{24}.
\end{equation}

To obtain the mean, multiply the expansion by $\delta N$ and integrate. For the variance, multiply by $(\delta N)^2$, divide by the corrected normalization and subtract the square of the mean. This gives

\begin{equation}\label{nextmom}
\begin{aligned}\langle N\rangle&\simeq N_{\max}+\frac{\Phi'''\sigma_N^4}{2},\\\vv N&\simeq\sigma_N^2+\frac{\Phi^{(4)}\sigma_N^6}{2}+(\Phi''')^2\sigma_N^8.\end{aligned}
\end{equation}

For any smooth function $P(N)$, including subsystem pressure, the same procedure gives $\langle P\rangle\simeq P(N_{\max})+P'(N_{\max})\Phi'''\sigma_N^4/2+P''(N_{\max})\sigma_N^2/2$. Factorials are already included in $\Phi$ here, so no additional Stirling prefactor should be inserted.

\fig{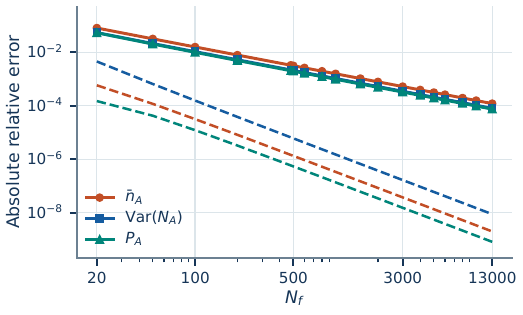}{Absolute relative error of the Gaussian approximation (solid lines) and the approximation with the next correction (dashed lines) in the reservoir model of Section~\ref{sec:bath}. Horizontal axis: total multiplicity $N_f$.}

For model~\eqref{model}, it is convenient instead to extract the Stirling prefactor as in Eq.~\eqref{gauss}. In this appendix only, write $\beta=Bn^*$ and $D=1+2Bn^*$. Keeping terms through $1/V$ gives

\begin{equation}\label{scalar}
\begin{aligned}\ln\mathcal Z_s&=\ln\mathcal Z_{s,G}+A_s/V+O(V^{-2}),\\n^* A_s&=\frac{\beta^2}{2D}\left(s-\frac1D\right)^2-\frac{2\beta^3}{3D^3}.\end{aligned}
\end{equation}

Here $\ln\mathcal Z_{s,G}$ denotes the three explicit terms in Eq.~\eqref{gauss}. For $s=1$, $n^*A_1=2\beta^3(\beta-1/3)/D^3$. Thus $A_1$ starts at third order in interaction, rather than first or second. For a homogeneous multicomponent quadratic model, the general result can be written as follows. Let $\mathsf n=\mathrm{diag}(n_i)$ and $H$ be defined in Eq.~\eqref{H}. For $q$ independent exact linear constraints, the columns of $U$ form a full integer basis of the allowed particle-number changes. After substituting $\mathbf N=V\mathbf n+\sqrt V\mathbf y$, the covariance of $\mathbf y$ is $G=U(U^tHU)^{-1}U^t$. For an unconstrained gas $G=H^{-1}$. Introduce $\mathcal H=\sum_i n_i[1+\ln(z_i/n_i)]-\sum_{ij}B_{ij}n_i n_j$, where $z_i=g_i\varphi(m_i,T)\e^{\mu_i/T}$. The Gaussian result including the measure of the allowed integer lattice is

\begin{equation}\label{pref}
\mathcal Z_G=\frac{\exp[V\mathcal H+s\sum_iB_{ii}n_i]}{(2\pi V)^{q/2}\sqrt{\det(U^tHU)\prod_i n_i}}.
\end{equation}

The next terms $\mathcal U_1/\sqrt V+\mathcal U_2/V$ in the logarithm of the integrand are

\begin{equation}\label{wick}
\begin{aligned}\mathcal U_1&=\sum_i\left[\left(sB_{ii}-\frac1{2n_i}\right)y_i+\frac{y_i^3}{6n_i^2}\right],\\\mathcal U_2&=\sum_i\left[-\frac1{12n_i}+\frac{y_i^2}{4n_i^2}-\frac{y_i^4}{12n_i^3}\right].\end{aligned}
\end{equation}

Thus $A_s=\langle\mathcal U_2+\mathcal U_1^2/2\rangle_G$. Substituting $\langle y_i^4\rangle_G=3G_{ii}^2$ and $\langle y_i^3 y_j^3\rangle_G=9G_{ii}G_{jj}G_{ij}+6G_{ij}^3$ gives

\begin{equation}\label{manyA}
\begin{aligned}A_s&=\tfrac12\mathbf d^tG\mathbf d+\sum_{ij}\frac{C_{ij}^3}{12n_i^2n_j^2},\\C&=G-\mathsf n,\qquad d_i=sB_{ii}+\frac{C_{ii}}{2n_i^2}.\end{aligned}
\end{equation}

The cube denotes an elementwise power. Here $C$ is not the geometric pressure coefficient. In an open system $G=(\mathsf n^{-1}+2B)^{-1}$, so $C=-2\mathsf n B\mathsf n+O(B^2)$. For $s=1$ the linear term in $d_i$ disappears, and hence

\begin{equation}\label{cubic}
A_1=-\frac23\sum_{ij}n_i n_j B_{ij}^3+O(B^4).
\end{equation}

This cancellation holds for the open homogeneous quadratic model, not for arbitrary ensembles. For instance, for two ideal components with opposite charges, $Q_f=0$ and $n_+=n_-=n$, Eq.~\eqref{manyA} gives $A_1=1/(16n)$, in agreement with the asymptotics of $I_0(2Vn)$. In a numerical test with $V=130000\,\fm^3$, $(B_{11},B_{12},B_{22})=(2,0.6,1)\,\fm^3$, densities $(0.06,0.04)$ in the open system and $(0.05,0.05)$ at $Q=0$, the values are $A_1=-0.00672655$ and $0.350082\,\fm^3$; direct sums give $-0.00672657$ and $0.350100\,\fm^3$.

For rare species with mean occupation of order unity, the Gaussian approximation is inadequate even at large total multiplicity. In a hybrid calculation one can keep the rare baryon sum discrete and evaluate the pion charge using Bessel-function asymptotics. If $l$ is an integer charge, $y=V\varphi(m_+,T)$ and $h_l=l/\sqrt{2y}$, then at bounded $h_l$

\begin{equation}\label{hybrid}
\e^{-2y}I_l(2y)=\frac{\e^{-h_l^2/2}}{\sqrt{4\pi y}}\left[1+\frac{h_l^4-6h_l^2+3}{48y}+O(y^{-2})\right].
\end{equation}

For the nine-species test model $\pi^{0,\pm},K^\pm,p,\bar p,n,\bar n$ at $T=147$ MeV and ideal pion multiplicity scale 20, the correction reduces the relative error of the variance of the proton--antiproton number difference from $1.68\cdot10^{-3}$ to $1.48\cdot10^{-4}$; at scale 13000, from $1.48\cdot10^{-6}$ to $1.96\cdot10^{-10}$.

In the critical region of the classical van der Waals equation the quadratic curvature vanishes; the leading term in the exponent is fourth order in the density deviation. Set $t=V^{1/4}(n-n_c)$ and $\mu=\mu_c+T_c\alpha_c/V$. For the weight with $aN^2$ the result is

\[\e^{-c_4t^4}\left[1+V^{-1/4}\left(\left[\alpha_c-\frac1{2n_c}\right]t-c_5t^5\right)+O(V^{-1/2})\right],\] \[c_4=\frac{243b^3}{64},\qquad c_5=-\frac{729b^4}{320}.\]

The density width now scales as $V^{-1/4}$ rather than $V^{-1/2}$. This explains the growth of the scaled variance in Fig.~\ref{fig:variance}. In the test model ($a=329\,\MeV\,\fm^3$, $b=3.42\,\fm^3$) at $T=T_c$, the maximum of the variance corresponds to a chemical-potential shift relative to $\mu_c$ of $0.302$ MeV for $V=600$ fm$^3$ and $0.181$ MeV for $V=1000$ fm$^3$. Asymptotically $V(\mu_{\max}-\mu_c)\to181.22\,\MeV\,\fm^3$. Replacing $aN^2$ by $aN(N-1)$ adds $a$ to this coefficient without changing the bulk critical point.

\fig{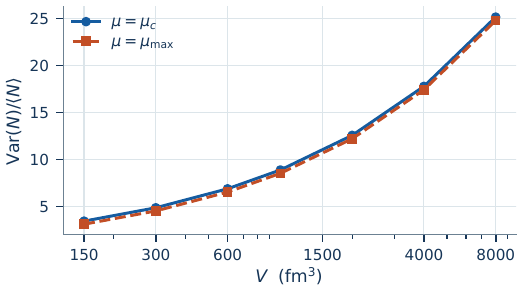}{Variance divided by mean particle number at the classical critical temperature. Solid curve: at bulk $\mu_c$; dashed curve: at the $\mu$ maximizing the variance for each $V$.}

\section{Pair integrals and potential checks}\label{app:pair}

For the sphere accessible to the particle centres, evaluate Eq.~\eqref{BRsplit} at $d<L\leq2R$. Write $\eta_w=\exp(u/T)-1$ and $M_j=(1+\eta_w)d^j-\eta_w L^j$. Integration over $r$ gives

\begin{equation}\label{sphere}
\begin{aligned}B_R&=B-\frac{3\pi M_4}{8R}+\frac{\pi M_6}{48R^3},\\ C_R&=B-\frac{\pi M_4}{2R}+\frac{\pi M_6}{24R^3},\qquad B=\frac{2\pi M_3}{3}.\end{aligned}
\end{equation}

If $B=0$ and $M_4\ne0$, then $B_R\sim R^{-1}$. For an ellipsoid with semiaxes $a_i$, one averages the spherical factor over directions with $R^{-2}$ replaced by $\sum_i\hat s_i^2/a_i^2$, where $\hat s$ is the unit vector along the relative separation (including the overlap cutoff). A smooth profile requires a density-overlap integral. The third virial coefficient of the classical bulk system is given by the triangle integral

\begin{equation}\label{B3}
B_3=\frac{8\pi^2}{3}\int_0^L\dd r\int_0^L\dd s\,rs\,w(r)w(s)\int_{|r-s|}^{r+s}t\,w(t)\dd t,
\end{equation}

where $w(r)=1-\exp[-U(r)/T]$. For the potential used here at $B=0$, $B_3=0.12470$ fm$^6$. This estimates the size of the omitted bulk pressure terms, not the error of $X_Q$.

Pion interactions can be determined independently from scattering phase shifts. In an elastic channel with isospin $I$ and angular momentum $J$, the contribution to $P/T$ at zero chemical potentials is (the Beth--Uhlenbeck formula)~\cite{dmb,cfd}

\begin{equation}\label{phase}
(2I+1)(2J+1)\int_{2m_\pi}^{M_{\rm inel}}\frac{\dd M}{\pi}\frac{\dd\delta_{IJ}(M)}{\dd M}\varphi(M,T).
\end{equation}

Here $M$ is the pair invariant mass and $M_{\rm inel}$ the upper limit of the chosen elastic region. Using the phase shifts of Ref.~\cite{cfd} up to $850$ MeV at $T=147$ MeV gives $S$-wave contributions with $I=0,2$ of $+0.6823$ and $-0.7318\,\unitp$, respectively. Their sum is $-0.0495\,\unitp$. Resonant and other channels are not included. A small sum of isospin contributions therefore does not determine the parameters of individual charge channels.

\section{Derivation of the charge-fluctuation correction}\label{app:charge}

To derive Eq.~\eqref{main}, let $I_\alpha$ be one if particle $\alpha$ lies in region $A$ and zero otherwise. Under exact neutrality $Q_A=\sum_\alpha q_\alpha(I_\alpha-x)$. In an independent gas the mean of $I_\alpha$ is $x$. The mean product of centred indicators of different particles vanishes. At first pair order only the interaction of this particular pair survives. Average $(I_\alpha-x)(I_\beta-x)w_{ij}$ over the four possible placements of two particles. Case $AA$ gives $2x^2(1-x)^2 K_{AA}^{ij}$; $AD$ and $DA$ give $-2x^2(1-x)^2K_{AD}^{ij}$ each; case $DD$ gives $2x^2(1-x)^2K_{DD}^{ij}$. Thus,

\begin{equation}\label{bond}
\langle(I_\alpha-x)(I_\beta-x)w_{ij}\rangle_0=2x^2(1-x)^2(K_{AA}^{ij}-2K_{AD}^{ij}+K_{DD}^{ij}).
\end{equation}

The diagonal contribution to $\langle Q_A^2\rangle/\langle M\rangle$ is $p(1-2x)+x^2$. Subtracting $p(1-p)$ leaves $(p-x)^2$, of second order in $\epsilon$. The squared mean charge is also second order. For distinct particles, sum Eq.~\eqref{bond} over ordered pairs; differentiation of $1-\epsilon w$ gives a minus sign. Including the factor in Eq.~\eqref{X} gives

\begin{equation}\label{response}
\left.\frac{\partial X_Q}{\partial\epsilon}\right|_{0^+}=-\frac{\sum_{ij}Q_iQ_j\langle N_i(N_j-\delta_{ij})\rangle_0\mathcal K_{ij}}{\langle M\rangle_0}.
\end{equation}

For identical pair functions, take $\mathcal K$ outside the sum. In each neutral event, $\sum_{ij}Q_iQ_jN_i(N_j-\delta_{ij})=Q_f^2-M=-M$. The multiplicity moments thus cancel, and Eq.~\eqref{main} follows after substitution of the geometric integrals~\eqref{lens}; this cancellation is the reason for the simplicity of the result. For different charge channels it no longer occurs.

For a direct numerical check, retain only the first pair term in the exponent. Let $N$ be total multiplicity, $k=N_A$, and $c_N$ the coefficient of the ideal partition function at prescribed $N$ and fixed total charge. With identical pair functions, the placement weight is

\begin{equation}\label{joint}
\begin{aligned}W(N,k)&=c_N\binom Nk x^k(1-x)^{N-k}\e^{-\epsilon S_k},\\S_k&=K_{AA}k(k-1)+2K_{AD}k(N-k)+K_{DD}(N-k)(N-k-1).\end{aligned}
\end{equation}

If $\bar M_N$ is the mean number of charged particles at fixed $N$, their placements at fixed $k$ are hypergeometrically distributed. Their variance and the charged fraction in the inner region after averaging with Eq.~\eqref{joint} are

\begin{equation}\label{hyp}
\vv Q_A=\left\langle\bar M_N\frac{k(N-k)}{N(N-1)}\right\rangle,\qquad p=\frac{\langle\bar M_N k/N\rangle}{\langle\bar M_N\rangle}.
\end{equation}

For $N<2$ the variance contribution is zero. The term $\bar M_N k/N$ is defined to be zero for $N=0$. Equations~\eqref{joint}--\eqref{hyp} are used for direct summation in Fig.~\ref{fig:charge}. In the nine-species test model with conserved $\mathcal B_f=Q_f=S_f=0$ at $V=600$ fm$^3$, the sum gives $\langle N\rangle=75.87$, $P=18.691\,\unitp$, $\operatorname{Var}Q_A=10.0067$, $X_Q=0.07990\,\fm^3$; without $AD$ pairs the values are 75.36, 18.647, 9.8963 and 0.05399. The common potential serves to check conservation laws, not to fit all hadron interactions physically.

\fig{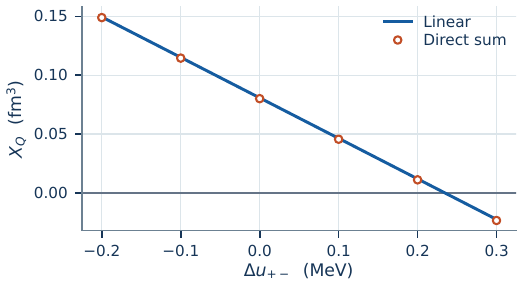}{Change of $X_Q$ when varying the well depth only for the $\pi^+\pi^-$ pair. Line: linear response; points: direct sums in the pair model. Other parameters as in Table~\ref{tab:charge}.}

Increasing the well depth for oppositely charged pions by 0.10 and 0.30 MeV gives $X_Q=0.04558$ and $-0.02347\,\fm^3$. The full variance in the second case increases from 7.6882 to 7.6894. Thus the sign change of the residual (Fig.~\ref{fig:channel}) is not a change in the sign of the variance. These results refer to the test model and cannot be interpreted as a measured difference between charge-channel potentials.

\section*{Numerical data} The cold-matter tables of Ref.~\cite{nscomp} are part of a separate, unpublished study. They are used in Sec.~\ref{sec:dense_response} and Fig.~\ref{fig:response}; access to them for review can be arranged with the author. The meson isotherm and the density-dependent nuclear functional can be reproduced independently from the parameters given in the text.

\section*{Use of artificial intelligence} OpenAI ChatGPT and Anthropic Claude were used to assist with mathematical derivations, numerical calculations, code development, verification of results, preparation of figures, literature search, and language editing and translation. The author takes full responsibility for the scientific results and the entire content of the manuscript.

\begingroup
\setstretch{1.04}

\endgroup

\begin{thebibliography}{99}
\setlength{\itemsep}{4pt plus 1pt}
\setlength{\parskip}{0pt}

\bibitem{gkk} M. I. Gorenstein, A. P. Kostyuk and Ya. D. Krivenko, Van der Waals excluded-volume model of multicomponent hadron gas, J. Phys. G \textbf{25}, L75--L83 (1999). \doi{10.1088/0954-3899/25/9/102}.
\bibitem{old} Ya. D. Krivenko-Emetov, Multicomponent van der Waals model of a nuclear fireball in the freeze-out stage, Lett. High Energy Phys. \textbf{2023}, 401 (2023). \doi{10.31526/LHEP.2023.401}.
\bibitem{attr} Y. Krivenko-Emetov, Attractive inter-particle force in van der Waals model of hadron gas in the grand canonical ensemble (2019). \pre{1909.08441}.
\bibitem{smet} Y. D. Krivenko-Emetov and A. I. Smetana, Chemical potential of a hadronic fireball in the freeze-out stage (2023). \pre{2305.09976}.
\bibitem{multi} V. Vovchenko, A. Motornenko, P. Alba, M. I. Gorenstein, L. M. Satarov and H. Stoecker, Multicomponent van der Waals equation of state: Applications in nuclear and hadronic physics, Phys. Rev. C \textbf{96}, 045202 (2017). \doi{10.1103/PhysRevC.96.045202}.
\bibitem{alice} ALICE Collaboration, The ALICE experiment: a journey through QCD, Eur. Phys. J. C \textbf{84}, 813 (2024), Table 3. \doi{10.1140/epjc/s10052-024-12935-y}.
\bibitem{song} C. Song and V. Koch, Chemical relaxation time of pions in hot hadronic matter, Phys. Rev. C \textbf{55}, 3026 (1997). \doi{10.1103/PhysRevC.55.3026}.
\bibitem{pob} R. V. Poberezhnyuk et al., Critical point fluctuations: Finite size and global charge conservation effects, Phys. Rev. C \textbf{102}, 024908 (2020). \doi{10.1103/PhysRevC.102.024908}.
\bibitem{sam} V. Vovchenko, O. Savchuk, R. V. Poberezhnyuk, M. I. Gorenstein and V. Koch, Connecting fluctuation measurements in heavy-ion collisions with the grand-canonical susceptibilities, Phys. Lett. B \textbf{811}, 135868 (2020). \doi{10.1016/j.physletb.2020.135868}.
\bibitem{samq} V. Vovchenko, R. V. Poberezhnyuk and V. Koch, Cumulants of multiple conserved charges and global conservation laws, JHEP \textbf{10}, 089 (2020). \doi{10.1007/JHEP10(2020)089}.
\bibitem{sam3} R. Poberezhniuk, V. A. Kuznietsov, G. Pihan and V. Vovchenko, Subensemble acceptance method 3.0: general corrections to cumulants from exact conservation constraints, JHEP \textbf{10}, 080 (2026). \doi{10.1007/JHEP10(2026)080}.
\bibitem{barej} M. Barej and A. Bzdak, Cumulants from short-range correlations and baryon number conservation at next-to-leading order, Phys. Rev. C \textbf{107}, 034914 (2023). \doi{10.1103/PhysRevC.107.034914}.
\bibitem{alicen} ALICE Collaboration, Centrality dependence of the pseudorapidity density distribution for charged particles in Pb--Pb collisions at $\sqrt{s_{NN}}=5.02$ TeV, Phys. Lett. B \textbf{772}, 567--577 (2017). \doi{10.1016/j.physletb.2017.07.017}.
\bibitem{pore} I. Urrutia and G. Castelletti, Two interacting particles in a spherical pore, J. Chem. Phys. \textbf{134}, 064508 (2011). \doi{10.1063/1.3544681}.
\bibitem{kruger} P. Krüger and T. J. H. Vlugt, Size and shape dependence of finite-volume Kirkwood--Buff integrals, Phys. Rev. E \textbf{97}, 051301(R) (2018). \doi{10.1103/PhysRevE.97.051301}.
\bibitem{pdg} S. Navas et al. (Particle Data Group), Review of Particle Physics, Phys. Rev. D \textbf{110}, 030001 (2024). \doi{10.1103/PhysRevD.110.030001}, \href{https://pdg.lbl.gov/2025/tables/rpp2025-tab-mesons-light.pdf}{2025 update, meson tables}.
\bibitem{dmb} R. Dashen, S.-K. Ma and H. J. Bernstein, S-matrix formulation of statistical mechanics, Phys. Rev. \textbf{187}, 345 (1969). \doi{10.1103/PhysRev.187.345}.
\bibitem{cancel} W. Broniowski, F. Giacosa and V. Begun, Cancellation of the sigma meson in thermal models, Phys. Rev. C \textbf{92}, 034905 (2015). \doi{10.1103/PhysRevC.92.034905}.
\bibitem{cfd} R. García-Martín, R. Kamiński, J. R. Peláez, J. Ruiz de Elvira and F. J. Ynduráin, Pion-pion scattering amplitude. IV. Improved analysis with once subtracted Roy-like equations up to 1100 MeV, Phys. Rev. D \textbf{83}, 074004 (2011). \doi{10.1103/PhysRevD.83.074004}.
\bibitem{hadesT} HADES Collaboration, Probing dense baryon-rich matter with virtual photons, Nature Phys. \textbf{15}, 1040--1045 (2019). \doi{10.1038/s41567-019-0583-8}.
\bibitem{hadesfit} A. Motornenko, J. Steinheimer, V. Vovchenko, R. Stock and H. Stoecker, Ambiguities in the hadro-chemical freeze-out of Au+Au collisions at SIS18 energies and how to resolve them, Phys. Lett. B \textbf{822}, 136703 (2021). \doi{10.1016/j.physletb.2021.136703}.
\bibitem{hicdense} A. Sorensen et al., Dense nuclear matter equation of state from heavy-ion collisions, Prog. Part. Nucl. Phys. \textbf{134}, 104080 (2024). \doi{10.1016/j.ppnp.2023.104080}.
\bibitem{indra} INDRA Collaboration, Characteristics of the fragments produced in central collisions of $^{129}$Xe+$^{\rm nat}$Sn from 32$A$ to 50$A$ MeV, Phys. Rev. C \textbf{67}, 064613 (2003). \doi{10.1103/PhysRevC.67.064613}.
\bibitem{fermi} V. Vovchenko, D. V. Anchishkin and M. I. Gorenstein, Van der Waals equation of state with Fermi statistics for nuclear matter, Phys. Rev. C \textbf{91}, 064314 (2015). \doi{10.1103/PhysRevC.91.064314}.
\bibitem{fed} S. N. Fedotkin, A. G. Magner and U. V. Grygoriev, Quantum statistics effects near the critical point in systems with different interparticle interactions, Phys. Rev. C \textbf{105}, 024621 (2022). \doi{10.1103/PhysRevC.105.024621}.
\bibitem{shabal} Y. D. Krivenko-Emetov and G. Shabal, Equation of state of dense matter: Pauli degeneracy, pairing correlations, and implications for neutron stars (2026). \pre{2605.01618v2}.
\bibitem{elliott} J. B. Elliott, P. T. Lake, L. G. Moretto and L. Phair, Determination of the coexistence curve, critical temperature, density, and pressure of bulk nuclear matter from fragment emission data, Phys. Rev. C \textbf{87}, 054622 (2013). \doi{10.1103/PhysRevC.87.054622}.
\bibitem{natowitz} J. B. Natowitz et al., Limiting temperatures and the equation of state of nuclear matter, Phys. Rev. Lett. \textbf{89}, 212701 (2002). \doi{10.1103/PhysRevLett.89.212701}. \pre{nucl-ex/0204015}.
\bibitem{garg} U. Garg and G. Colò, The compression-mode giant resonances and nuclear incompressibility, Prog. Part. Nucl. Phys. \textbf{101}, 55--95 (2018). \doi{10.1016/j.ppnp.2018.03.001}. \pre{1801.03672}.
\bibitem{fopi} A. Le Fèvre, Y. Leifels, W. Reisdorf, J. Aichelin and Ch. Hartnack, Constraining the nuclear matter equation of state around twice saturation density, Nucl. Phys. A \textbf{945}, 112--133 (2016). \doi{10.1016/j.nuclphysa.2015.09.015}.
\bibitem{realgas} V. Vovchenko, Equations of state for real gases on the nuclear scale, Phys. Rev. C \textbf{96}, 015206 (2017). \doi{10.1103/PhysRevC.96.015206}.
\bibitem{ddvdw} M. Dutra, B. M. Santos and O. Lourenço, Constraints and correlations of nuclear matter parameters from a density-dependent van der Waals model, J. Phys. G \textbf{47}, 035101 (2020). \doi{10.1088/1361-6471/ab5774}. \pre{2002.02437}.
\bibitem{alp} F. Alp, Y. Dietz, K. Hebeler and A. Schwenk, Equation of state and Fermi liquid properties of dense matter based on chiral effective field theory interactions, Phys. Rev. C \textbf{112}, 055802 (2025). \doi{10.1103/ls3l-dn1y}. \pre{2504.18259}.
\bibitem{bcs} J. Bardeen, L. N. Cooper and J. R. Schrieffer, Theory of superconductivity, Phys. Rev. \textbf{108}, 1175--1204 (1957). \doi{10.1103/PhysRev.108.1175}.
\bibitem{nscomp} Ya. D. Krivenko-Emetov, Multicomponent hadronic and quark matter in massive neutron stars (2026), unpublished manuscript and associated numerical tables.
\bibitem{qhcbridge} T. Kojo, G. Baym and T. Hatsuda, Implications of NICER for neutron star matter: the QHC21 equation of state, Astrophys. J. \textbf{934}, 46 (2022). \doi{10.3847/1538-4357/ac7876}. \pre{2111.11919}.
\bibitem{hauer} M. Hauer, V. V. Begun and M. I. Gorenstein, Multiplicity distributions in canonical and microcanonical statistical ensembles, Eur. Phys. J. C \textbf{58}, 83 (2008). \doi{10.1140/epjc/s10052-008-0724-1}.
\bibitem{begun} V. V. Begun, M. I. Gorenstein, A. P. Kostyuk and O. S. Zozulya, Particle number fluctuations in the microcanonical ensemble, Phys. Rev. C \textbf{71}, 054904 (2005). \doi{10.1103/PhysRevC.71.054904}.
\bibitem{netq} ALICE Collaboration, Net-charge fluctuations in Pb--Pb collisions at $\sqrt{s_{NN}}=2.76$ TeV, Phys. Rev. Lett. \textbf{110}, 152301 (2013). \doi{10.1103/PhysRevLett.110.152301}.
\bibitem{netp} ALICE Collaboration, Global baryon number conservation encoded in net-proton fluctuations measured in Pb--Pb collisions at $\sqrt{s_{NN}}=2.76$ TeV, Phys. Lett. B \textbf{807}, 135564 (2020). \doi{10.1016/j.physletb.2020.135564}.
\bibitem{andronic} A. Andronic, P. Braun-Munzinger, K. Redlich and J. Stachel, Decoding the phase structure of QCD via particle production at high energy, Nature \textbf{561}, 321 (2018). \doi{10.1038/s41586-018-0491-6}.
\bibitem{hot} HotQCD Collaboration, Chiral crossover in QCD at zero and non-zero chemical potentials, Phys. Lett. B \textbf{795}, 15 (2019). \doi{10.1016/j.physletb.2019.05.013}.
\end{thebibliography}
\end{document}